\documentclass[%
reprint,
superscriptaddress,
amsmath,amssymb,
prb,
floatfix,
showpacs,
]{revtex4-2}

\usepackage{graphicx}% Include figure files
\usepackage{dcolumn}% Align table columns on decimal point
\usepackage{bm}% bold math
\usepackage{hyperref}% add hypertext capabilities
\usepackage{ulem}
\usepackage[english]{babel}
\usepackage[utf8]{inputenc}
\usepackage{amssymb,amsfonts,amsmath,mathtools,mathrsfs}
\usepackage{relsize}
\usepackage{mdframed}
\usepackage[margin=0.6in]{geometry}
\usepackage{enumitem}
\usepackage{graphicx}
\usepackage{float}
\usepackage{url,hyperref}
\usepackage[table,usenames,dvipsnames]{xcolor}
\usepackage{gensymb}
\usepackage{grffile}

\hypersetup{
	colorlinks=true,
	linkcolor=Blue,
	filecolor=magenta,      
	urlcolor=Blue,
	citecolor=Blue,
}
\usepackage[bottom]{footmisc}
\usepackage[capitalize]{cleveref}
\usepackage{textcomp}
\usepackage{braket} % useful for expectations

\setcitestyle{line}
\usepackage{amsmath,amssymb,wasysym}

\makeatletter
\def\@fnsymbol#1{\ensuremath{\ifcase#1\or *\or \dagger\or \ddagger\or
   \mathsection\or \mathparagraph\or \|\or **\or \dagger\dagger
   \or \ddagger\ddagger \else\@ctrerr\fi}}
    \makeatother%to change the footnote symbol

\begin{document}

\title{Spin-Split Weyl States, Multiband Anisotropic Magnetotransport, and Intrinsic Spin Hall Effect in Polar Antiferromagnetic $\mathrm{GdGaSi}$}

\author{Manikantha Panda}
\address{Department of Physics, National Institute of Technology Andhra Pradesh, Tadepalligudem 534101, India}
\author{Prabuddha Kant Mishra}
\address{Department of Chemistry, Indian Institute of
Technology Delhi, New Delhi 110016, India}
\author{Sonali S. Pradhan}
\address{Department of Physics, Indian Institute of Technology Hyderabad, Kandi - 502285, Sangareddy, Telangana, India.}
\author{Haribrahma Singh}
\address{Department of Chemistry, Indian Institute of
Technology Delhi, New Delhi 110016, India}

\author{Rie Y. Umetsu}
\address{Institute for Materials Research, Tohoku University, 2-1-1 Katahira, Aoba-ku, Sendai 980-8577, Japan}
\address{Center for Science and Innovation in Spintronics, Tohoku University, 2-1-1 Katahira, Aoba-ku, Sendai 980-8577, Japan}

\author{Ashok Kumar Ganguli}
\email{ashok@chemistry.iitd.ac.in}
\address{Department of Chemistry, Indian Institute of
Technology Delhi, New Delhi 110016, India}
\address{Department of Chemical Sciences, Indian Institute of Science Education and Research, Berhampur, Odisha-760003, India}
\author{V. Kanchana}
\email{kanchana@phy.iith.ac.in}
\address{Department of Physics, Indian Institute of Technology Hyderabad, Kandi - 502285, Sangareddy, Telangana, India.}

\author{Tapas Paramanik} \email[E-mail: ]{tapas.phys@nitandhra.ac.in}
\address{Department of Physics, National Institute of Technology Andhra Pradesh, Tadepalligudem 534101, India}
% Abstract should be written in the present tense and impersonal style (i.e., avoid we), and be at most 200 words long

\begin{abstract}
Altermagnetic quantum materials offer a fertile platform for coupling broken symmetry with nontrivial band topology and spin-dependent transport for spintronic applications. Here, single-crystal synthesis, magnetotransport measurements, and first-principles calculations establish polar tetragonal $\mathrm{GdGaSi}$ ($I4_1md$) as an antiferromagnetic Weyl material exhibiting altermagnetic momentum-dependent spin splitting and a large intrinsic spin Hall response. Electronic structure calculations reveal inversion-symmetry-breaking spin splitting of $146\text{ meV}$, multiple Weyl points, and nontrivial topological surface states near the Fermi level. Magnetic measurements identify successive antiferromagnetic transitions at $T_N = 16.1\text{ K}$ and $T'_N = 15.4\text{ K}$, nearly isotropic susceptibility ($\chi_c / \chi_{ab} \approx 1$), and field-induced spin reorientations. Symmetry analysis of the AFM1 state (magnetic space group $I4_1'm'd$; spin-space group ${I}^{\bar{1}}4_1^{1}m^{\bar{1}}d^{\infty_{001}m}1$) demonstrates that sublattice-exchanging operations ($4_{001}^1$, $4_{001}^3$, $m_{1\bar{1}0}$, $m_{110}$) reverse spin splitting across symmetry-related momenta, generating alternating spin polarization and $90^\circ$-rotated spin-split Fermi surface sheets that remain robust against spin--orbit coupling. Transport measurements reveal metallic conduction, Fermi surface anisotropy across $T_N$, and multiband nonlinear Hall transport, while Weyl and spin-split states produce spin Berry-curvature hot spots yielding an intrinsic spin Hall conductivity of $448.6\ (\hbar/e)\text{ S cm}^{-1}$ at the Fermi level (up to $653\ (\hbar/e)\text{ S cm}^{-1}$).

\end{abstract}
\maketitle

% Text: Please use section headings and subheadings as specified below. For communications, all section headings apart from Experimental Section should be removed
% Please make the first reference to a display item bold: \textbf{Figure 1}
% Do not abbreviate Figure, Equation, etc.; display items are always singular, i.e., Figure 1 and 2.
% Equations are always singular, i.e., Equation 1 and 2, and should be inserted using the {equation} environment, not as graphics
% Please do not use footnotes in the text, additional information can be added to the Reference list.

\section{Introduction}

Quantum materials provide a platform in which crystal symmetry, electronic band structure, and magnetism can give rise to unconventional quasiparticles and transport phenomena. In particular, magnetic Weyl semimetals (WSMs) have attracted considerable interest because broken time-reversal symmetry can lift band degeneracies and generate Weyl nodes carrying nonzero Chern numbers. The associated Berry curvature can produce anomalous Hall \cite{WSM_AHE,liu2018giant,CoRuFeSi_AHE} and Nernst responses \cite{pati2026nodal,lyu2025modulation}, while the separation of Weyl nodes in momentum space gives rise to characteristic surface Fermi arcs and can manifest in magnetotransport through signatures associated with the chiral anomaly \cite{chiralanomaly_TaAs, chiralanomaly} (see Fig.\ref{xrd}(I)). In ordered magnetic state (in broken time reversal symmetry), distinct spin alignments therefore provides an additional degree of freedom for controlling Weyl states and their transport properties. In recent years, altermagnetic materials have emerged as a class of compensated magnets, in which the absence of a net magnetic moment is accompanied by momentum-dependent spin splitting and unconventional transverse and longitudinal transport responses \cite{GdAlSi_2D, CrSb_thinfilm} (see Fig.\ref{xrd}(II)). Experimental and theoretical studies of representative systems such as RuO$_2$, MnTe, Mn$_5$Si$_3$, and CrSb have demonstrated anomalous Hall effects, angular magnetoresistivity, spin-dependent transport, and other Berry-curvature-driven responses despite their compensated magnetic structures \cite{Smejkal_PRX2022,Smejkal_NRM2022,McClarty_PRL2024,Amin_Nature2024,
GonzalezBetancourt_npjSpintronics2024,Mn5Si3_AHE2024}. These developments suggest that combining altermagnetic order with Weyl topology can provide a distinct route to magnetic topological states.

Weyl altermagnets represent a particularly intriguing extension of conventional magnetic WSMs, in which the Weyl electronic structure is intertwined with the momentum-dependent exchange splitting intrinsic to an altermagnetic state \cite{li2025topological,yang2026anisotropic}. Unlike conventional magnetic WSMs, where Weyl physics can occur in a variety of magnetic configurations, an altermagnetic Weyl state can host Weyl crossings in a magnetically compensated system through symmetry-allowed, intrinsically nonrelativistic exchange splitting (see Fig.\ref{xrd}(III)). Since the exchange energy responsible for altermagnetic spin splitting can substantially exceed the relativistic energy scale of spin-orbit coupling, it offers a potentially robust route to spin-polarized topological states without requiring a macroscopic magnetization \cite{Smejkal2022Altermagnetism,li2025topological}. The resulting Weyl nodes and surface Fermi arcs can possess a pronounced spin character, enabling spin-selective surface states and anisotropic spin transport. Theoretical studies have further predicted symmetry-enforced Weyl points and unconventional nonlinear optical responses in altermagnetic Weyl systems \cite{SpinChernAltermagnet,Qu2025,Yoshida2026}. In particular, the predicted spin-current analogue of the quantized circular photogalvanic effect offers the possibility of generating topological spin currents without a net magnetic moment \cite{Yoshida2026}. Experimentally, high-resolution ARPES measurements and first-principles calculations on CrSb revealed pronounced momentum-dependent spin splitting, Weyl nodes, and associated topological Fermi arcs, providing evidence for the interplay between altermagnetism and Weyl topology \cite{li2025topological}. These developments establish Weyl altermagnets as a promising platform for investigating the interplay between compensated magnetism, topological electronic states, and spin-dependent transport \cite{Yang2026}.

Rare-earth intermetallics offer an attractive materials platform for realizing such physics because the localized $4f$ moments can establish long-range magnetic order while the itinerant electronic states provide the bands relevant to transport and topology \cite{}. In particular, the noncentrosymmetric LaPtSi-type family with space group $I4_1md$ provides a favorable structural environment for unconventional band crossings and momentum-dependent spin splitting. GdAlSi, a member of this family, has been reported as an antiferromagnetic Weyl system with altermagnetic characteristics \cite{GdAlSi_laha,GdAlSi_2D}. First-principles calculations revealed a collinear antiferromagnetic Weyl electronic structure with momentum-dependent, nonrelativistic spin splitting (NRSS), while ARPES measurements provided evidence for topological surface states; subsequent studies of GdAlSi thin films further demonstrated chiral-anomaly-related transport and symmetry-dependent anomalous Hall responses \cite{GdAlSi_laha,GdAlSi_2D}. These results establish the Gd-based LaPtSi-type compounds as an important materials family for exploring Weyl altermagnetism and its transport consequences but reported Weyl altermagnet candidates is limited in literature.

Motivated by these developments, we investigate single-crystalline GdGaSi, which crystallizes in the same noncentrosymmetric tetragonal \(I4_1md\) structure, isomorphic to GdAlSi. In our previous study, we established the antiferromagnetic semimetallic character of polycrystalline GdGaSi and investigated its magnetic and magnetotransport properties \cite{GdGaSi}. The structural relationship with GdAlSi motivates further investigation of GdGaSi as a potential candidate for Weyl altermagnet. In the present work, we extend our study to high-quality single crystals and identified sevaral Weyl crossings within the altermagnetic electronic structure of GdGaSi through DFT calculations. We investigate the magnetic properties through dc magnetization and characterize the anisotropic electrical transport through temperature-dependent resistivity, magnetoresistance (MR), angular-dependent magnetoresistance (AMR) in different applied field configurations, and Hall effect. The obtained results establish GdGaSi as a promising candidate for Weyl altermagnetism within the noncentrosymmetric LaPtSi-type family.

\section{Structural, magnetic, and electronic Properties}

%%%%%%%%%%%%%%%%%%%%%%%%%%%%%%%%%%%%
\begin{figure*}[http]
\begin{center}   
\includegraphics[width=0.9 \linewidth,angle=0,clip=true]{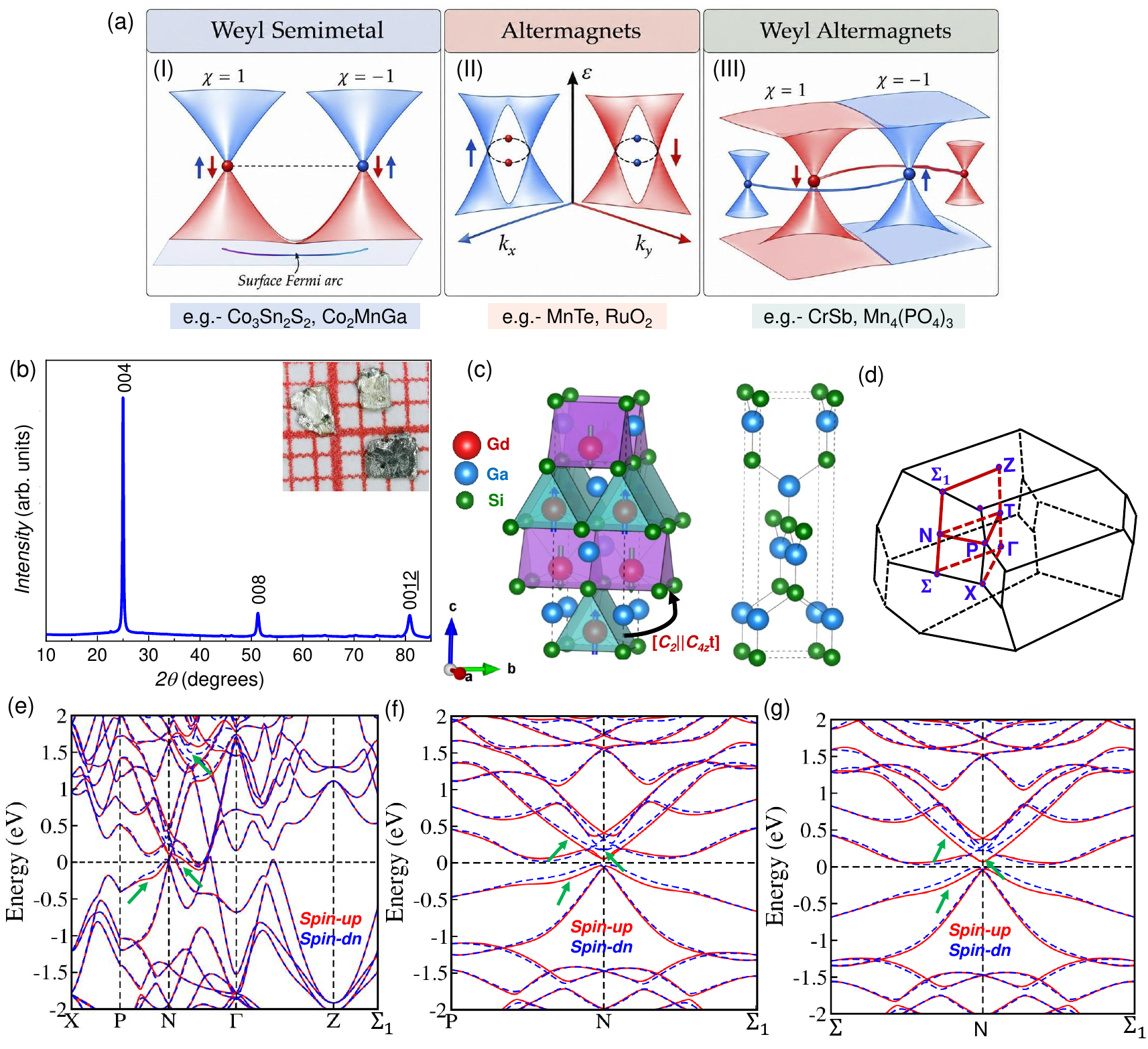}
\caption{(Color online) (a) Schematic illustration of (I) a conventional Weyl semimetal with Weyl points of opposite chirality (\(\chi=\pm1\)) connected by surface Fermi arcs, (II) an altermagnet exhibiting momentum-dependent spin splitting along orthogonal directions (\(k_x\) and \(k_y\)), and (III) a Weyl altermagnet, in which Weyl topology and altermagnetic spin splitting coexist, giving rise to spin-polarized topological band crossings.(b) X-ray diffraction pattern measured on an as-grown single crystal of GdGaSi using a powder diffractometer without grinding. The pattern is dominated by (00l) reflections signifies the crystal is grown along c-axis. (c) Tetragonal crystal structure of GdGaSi in the energetically favorable AFM1 magnetic configuration. The GdSi$_6$ coordination units are highlighted by light magenta and cyan prism-like polyhedra related by the symmetry operation $[C_{2} \parallel C_{4z}t]$, while the right panel shows the arrangement of the Ga and Si atoms.
(d) Bulk Brillouin zone (BZ). 
(e–g) Spin-polarized bulk band structures of the system without SOC, plotted along different high-symmetry paths, including $X$–$P$–$N$-$\Gamma$–$Z$–$\Sigma_{1}$, $P$–$N$–$\Sigma_{1}$, and $\Sigma$–$N$–$\Sigma_{1}$. Significant band splitting is observed along selected high-symmetry directions.}
\label{xrd}
\end{center}
\end{figure*} 

%%%%%%%%%%%%%%%%%%%%%%%%%%%%%%%%%%%%%
%%%%%%%%%%%%%%%%%%%%%%%%%%%%%%%%%%%%
\begin{figure*}[t!]
\begin{center}
    
\includegraphics[width=0.7\linewidth,angle=0,clip=true]{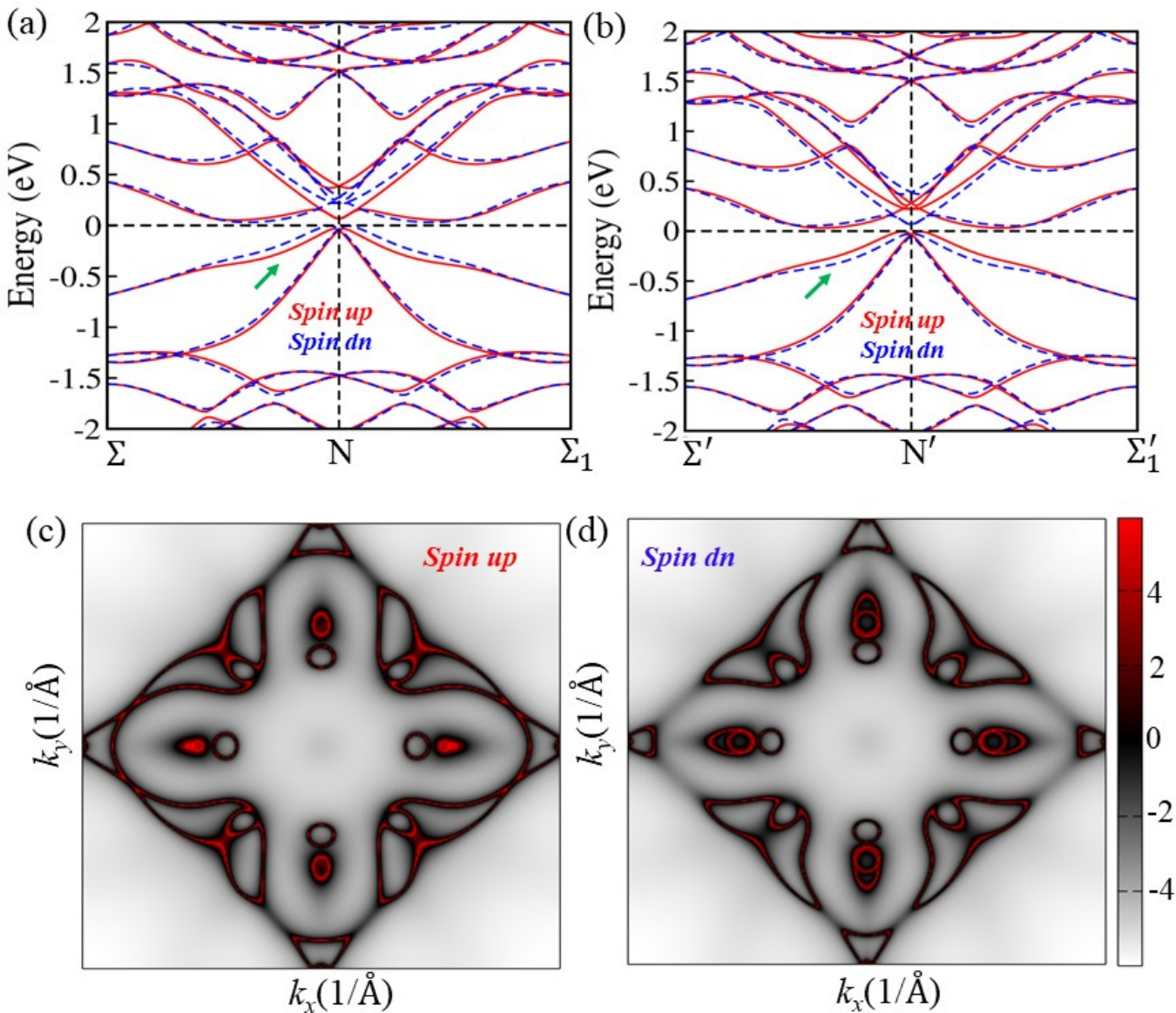}
\caption{Momentum-dependent spin polarization and spin-resolved Fermi surface of GdGaSi. 
(a,b) Spin-resolved bulk band structures along the orthogonal 
$\Sigma$--$N$--$\Sigma_1$ and $\Sigma'$--$N'$--$\Sigma_1'$ directions, respectively, 
related by a $90^\circ$ rotation and exhibiting reversed spin polarization.  (c,d) Corresponding spin-resolved  Fermi-surface 
contours projected onto the $k_z=0$ plane for the spin-up and spin-down channels, 
respectively, showing the $90^\circ$-rotated Fermi-surface features.}
\label{90fs}
\end{center}
\end{figure*}
%%%%%%%%%%%%%%%%%%%%%%%%%%%%%%%

 The X-ray diffraction (XRD) pattern of as-grown single crystal GdGaSi is shown in Fig.~\ref{xrd}(b), with preferred orientation along (00l) planes. Stoichiometric information can be found in \textcolor{blue}{Fig. S1 (a, b)} of the \textcolor{blue}{Supplementary material}. GdGaSi crystallizes in the LaPtSi-type structure, as discussed in our previous work \cite{GdGaSi}. Among the considered magnetic configurations, the AFM1 state characterized by in-plane ferromagnetic and out-of-plane antiferromagnetic (up--down--up--down) spin alignment, is energetically the most favorable. 
 %The preferred spin orientation lies along the [010] direction. 
%The calculated effective magnetic moment, $\mu_{\mathrm{eff}} = 7.55\ \mu_B$, agrees well with the theoretical value of $7.12\ \mu_B$ per Gd expected for the Gd$^{3+}$ ion \cite{GdGaSi}.

A defining feature of the crystal structure [Fig.~\ref{xrd}(c)] is the presence of two inequivalent Gd sublattices with distinct local coordination environments formed by Ga and Si atoms. The Gd-centered coordination polyhedra form a prism-like framework, with the two inequivalent environments exhibiting distinct in-plane orientations. The corresponding GdGa$_6$ and GdSi$_6$ coordination polyhedra are related by the $C_{4z}$ rotational symmetry of the tetragonal lattice, whose rotation axis is parallel to the $c$-axis. This symmetry-related arrangement provides the crystallographic framework for the momentum-dependent NRSS in GdGaSi.

%A defining feature of the crystal structure [Fig.~\ref{cry}(b)] is the presence of distinct local coordination environments of Ga and Si atoms surrounding the Gd sublattices, forming a prism-like framework. In particular, the GdGa$_6$ and GdSi$_6$ polyhedra associated with the two inequivalent Gd sublattices are related by a $C_{4z}$ rotational symmetry, with the rotation axis aligned along the $c$-axis of the tetragonal lattice. Within each sublattice, these coordination units are further rotated by $90^\circ$ relative to one another, as illustrated by the magenta and cyan prism-like polyhedra. This structural anisotropy plays a key role in enabling nonrelativistic spin splitting (NRSS) in GdGaSi.

Figures~\ref{xrd}(e--g) present the spin-resolved bulk electronic band structure without spin--orbit coupling (SOC). The system exhibits a semimetallic nature and a sizable spin splitting of up to $\sim$146~meV is observed at certain $k$-points, exhibiting a strong momentum dependence. While the bands along the $X$--$P$ and $\Gamma$--$Z$--$\Sigma_1$ directions remain spin-degenerate, pronounced splitting appears along other paths, such as $P$--$N$--$\Gamma$, $P$--$N$--$\Sigma_1$, and $\Sigma$--$N$--$\Sigma_1$. Notably, the spin polarization reverses between orthogonal directions, e.g., $\Sigma$--$N$--$\Sigma_1$ and $\Sigma'$--$N'$--$\Sigma_1'$, which are related by a $90^\circ$ rotation (see Fig.~\ref{90fs}(a--b)), a characteristic signature of altermagnating spin splitting \cite{Jadupati}.

To elucidate the symmetry origin of this momentum-dependent spin splitting, we analyze the magnetic and nonrelativistic spin-space symmetries of the AFM1 state. The magnetic ordering is described by the magnetic space group $I4_1'm'd$ and the spin-space group ${I}^{\bar{1}}4_1^{1}m^{\bar{1}}d^{\infty_{001}m}1$ \cite{aroyo2006bilbao, yu2026findspingroup}. The parent crystal has the body-centered tetragonal space group $I4_1md$ (No.~109). In the absence of SOC, the spin and spatial degrees of freedom are decoupled, and the corresponding spin-space group can be written as $\mathcal{G}_{\mathrm{SSG}}=[E\parallel H]+[C_2\parallel AH]$, where $H$ contains the spatial operations that preserve the two opposite-spin magnetic sublattices, whereas $AH=G-H$ contains those that exchange them. For the present AFM1 configuration, the two sets are obtained directly from the spin-space symmetry operations as $H=\{E,m_{100},m_{010},2_{001},\tau_I,\tau_I m_{100},\tau_I m_{010},\tau_I2_{001}\}$ and $AH=\{m_{1\bar{1}0},4_{001}^{1},4_{001}^{3},m_{110},\tau_I m_{1\bar{1}0},\tau_I4_{001}^{1},\tau_I4_{001}^{3},\tau_I m_{110}\}$, where $\tau_I=\{E\mid\frac{1}{2},\frac{1}{2},\frac{1}{2}\}$ denotes the body-centering translation \cite{aroyo2006bilbao}. The operations in $H$ preserve each magnetic sublattice, whereas those in $AH$ exchange the two opposite-spin sublattices and are therefore accompanied by a $C_2$ rotation in spin space. Consequently, for any $g\in AH$, $E_{\sigma}(\mathbf{k})=E_{-\sigma}(g\mathbf{k})$.

The relevant spin-exchanging operations act on crystal momentum as $4_{001}^{1}:(k_x,k_y,k_z)\rightarrow(-k_y,k_x,k_z)$, $4_{001}^{3}:(k_x,k_y,k_z)\rightarrow(k_y,-k_x,k_z)$, $m_{1\bar{1}0}:(k_x,k_y,k_z)\rightarrow(k_y,k_x,k_z)$, and $m_{110}:(k_x,k_y,k_z)\rightarrow(-k_y,-k_x,k_z)$. Thus, defining the spin-splitting energy as $\Delta E(\mathbf{k})=E_{\uparrow}(\mathbf{k})-E_{\downarrow}(\mathbf{k})$, the spin-exchanging operations impose $\Delta E(4_{001}^{1}\mathbf{k})=-\Delta E(\mathbf{k})$, with analogous relations for $4_{001}^{3}$, $m_{1\bar{1}0}$, and $m_{110}$. These relations require the spin splitting to reverse sign between symmetry-related momenta.
This symmetry directly explains the opposite spin polarization observed along the symmetry-related $\Sigma$--$N$--$\Sigma_1$ and $\Sigma'$--$N'$--$\Sigma'_1$ paths. In particular, the $4_{001}^{1}$ screw operation maps a momentum on one path onto the corresponding momentum on the symmetry-related path while exchanging the two spin sublattices. Hence, the spin polarization reverses between the two symmetry-related paths, as observed in Figs.~\ref{90fs}(a) and \ref{90fs}(b). Importantly, the $4_{001}^{1}$ operation maps a generic momentum on one path onto a distinct symmetry-related momentum rather than leaving it invariant. It therefore relates opposite-spin states at different momenta and does not, by itself, enforce spin degeneracy at a generic point on either path.

More generally, a spin-exchanging operation $g\in AH$ enforces opposite-spin degeneracy at a given momentum only when it belongs to the little group of that momentum, namely when $g\mathbf{k}=\mathbf{k}+\mathbf{G}$, where $\mathbf{G}$ is a reciprocal-lattice vector. When no spin-exchanging element of $AH$ leaves a generic momentum on a given path invariant, opposite-spin degeneracy is not symmetry enforced and a finite momentum-dependent spin splitting is allowed. This accounts for the finite spin splitting observed along the generic portions of the $P$--$N$ and $N$--$\Sigma_1$ paths in Fig.~\ref{xrd}(g). At symmetry-invariant momenta where a spin-exchanging operation belongs to the little group, the above relation instead requires $\Delta E(\mathbf{k})=0$. Thus, the momentum-dependent spin splitting and its alternating spin polarization in GdGaSi originate directly from the sublattice-exchanging elements of the nonrelativistic spin-space group.

The coexistence of alternating spin polarization along orthogonal momentum directions, together with spin degeneracy along specific high-symmetry paths, provides strong evidence for altermagnetic behavior in GdGaSi~\cite{Smejkal2022Altermagnetism,Smejkal2022Review,Jadupati}. This leads to a spin-split bulk Fermi surface in which the spin-up and spin-down sheets are rotated by $90^\circ$ relative to each other, as dictated by crystal symmetry. The projection of the Fermi surface onto the $k_z=0$ plane [Fig.~\ref{90fs}(c--d)] clearly demonstrates this feature.

Importantly, the altermagnetic spin splitting persists even without explicitly accounting for the strong correlation effects of the Gd-$f$ electrons, as shown in Fig.~\textcolor{blue}{S4(b)}. Upon inclusion of SOC, some band degeneracies are lifted and small gaps open along several high-symmetry directions, as shown in Fig.~\textcolor{blue}{S4(c)}. Nevertheless, the overall electronic structure near the Fermi level remains largely unchanged, indicating that the key altermagnetic and topological features are robust against SOC. In contrast, the paramagnetic phase without SOC exhibits fully spin-degenerate bands throughout the Brillouin zone owing to the combined $\mathcal{PT}$ symmetry (see Fig.~\textcolor{blue}{S5}). These results demonstrate that the observed spin splitting is primarily governed by the magnetic symmetry of the system rather than by electronic correlation effects.

%The comparison with other rare-earth-based altermagnetic candidates in Fig.~\textcolor reveals that GdGaSi exhibits a maximum spin-splitting energy (SSE) of approximately 146~meV, demonstrating appreciable momentum-dependent spin splitting and establishing it as a promising rare-earth-based altermagnetic candidate for spintronic applications

The comparison with other rare-earth-based altermagnetic candidates in Fig.~\textcolor{blue}{S6} reveals that GdGaSi exhibits a maximum spin-splitting energy (SSE) of approximately 146~meV. This substantial SSE demonstrates appreciable momentum-dependent spin splitting, highlighting the potential of GdGaSi as a promising rare-earth-based altermagnetic candidate for spintronic applications \cite{Jadupati,Puthusseri2026CePnictides,Sufyan2026HighThroughput}.

The magnetic susceptibility measurements reveal two successive magnetic transitions at 16.1 and 15.4~K (as shown in \textcolor{blue}{Fig. S2(a)}), followed by antiferromagnetic ordering in $\mathrm{GdGaSi}$. The negative Curie--Weiss temperatures for both field orientations indicate dominant antiferromagnetic interactions, while the effective magnetic moments are consistent with the free-ion value of Gd$^{3+}$. The magnetization curves exhibit multiple field-induced anomalies, suggesting a complex magnetic structure. Further details of the magnetic characterization are provided in the \textcolor{blue}{Supplementary Material}.

\section{Experimental investigations and results}

\begin{figure*}
\begin{center}
\includegraphics[width= 0.9\linewidth,angle=0,clip=true]{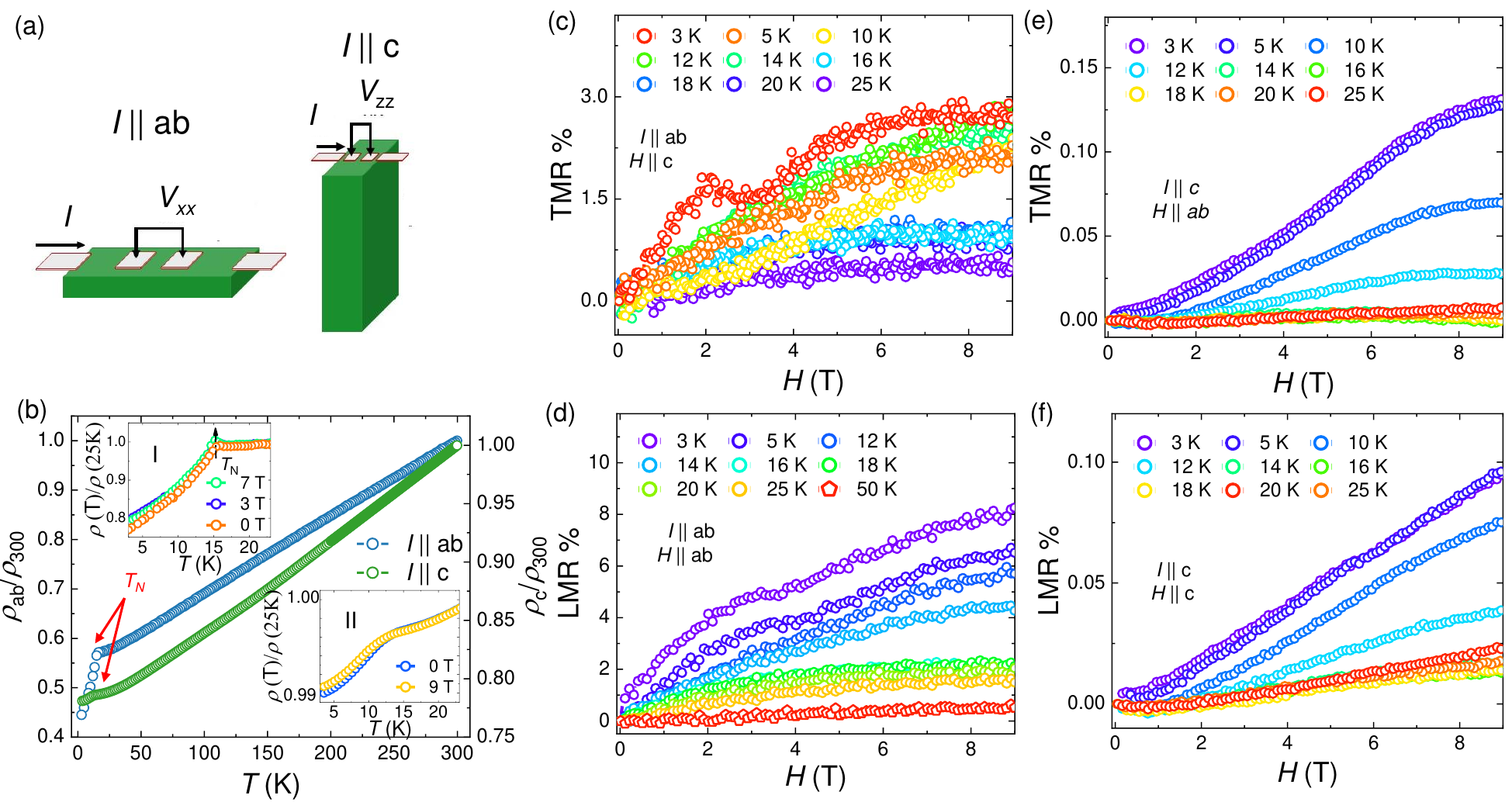}
\caption{(Color online) (a) Schematic diagram for the longitudinal resistivity measurements. (b) Temperature dependence of longitudinal resistivity under zero-field for current applied along ab-plane and along c-axis for temperature from 2 K to 300 K. (Inset (I) and (II) shows the field dependent behavior of normalized $R_{xx}$ in the temperature range 2-25 K, for $I\parallel ab$ $I\parallel c$, respectively)  (c,d) Transverse and longitudinal magnetoresistance measured at various temperatures for current applied along ab plane.  (e,f) Transverse and longitudinal magnetoresistance measured at various temperatures for current applied along c-axis.}
\label{RT}
\end{center}
\end{figure*}

%%%%%%%%%%%%%%%%%%%%%%%%%%%%%%%%%%%%%%%%%

%%%%%%%%%%%%%%
\begin{figure*}[t!]
\begin{center}
 \includegraphics[width=17cm, keepaspectratio=true]{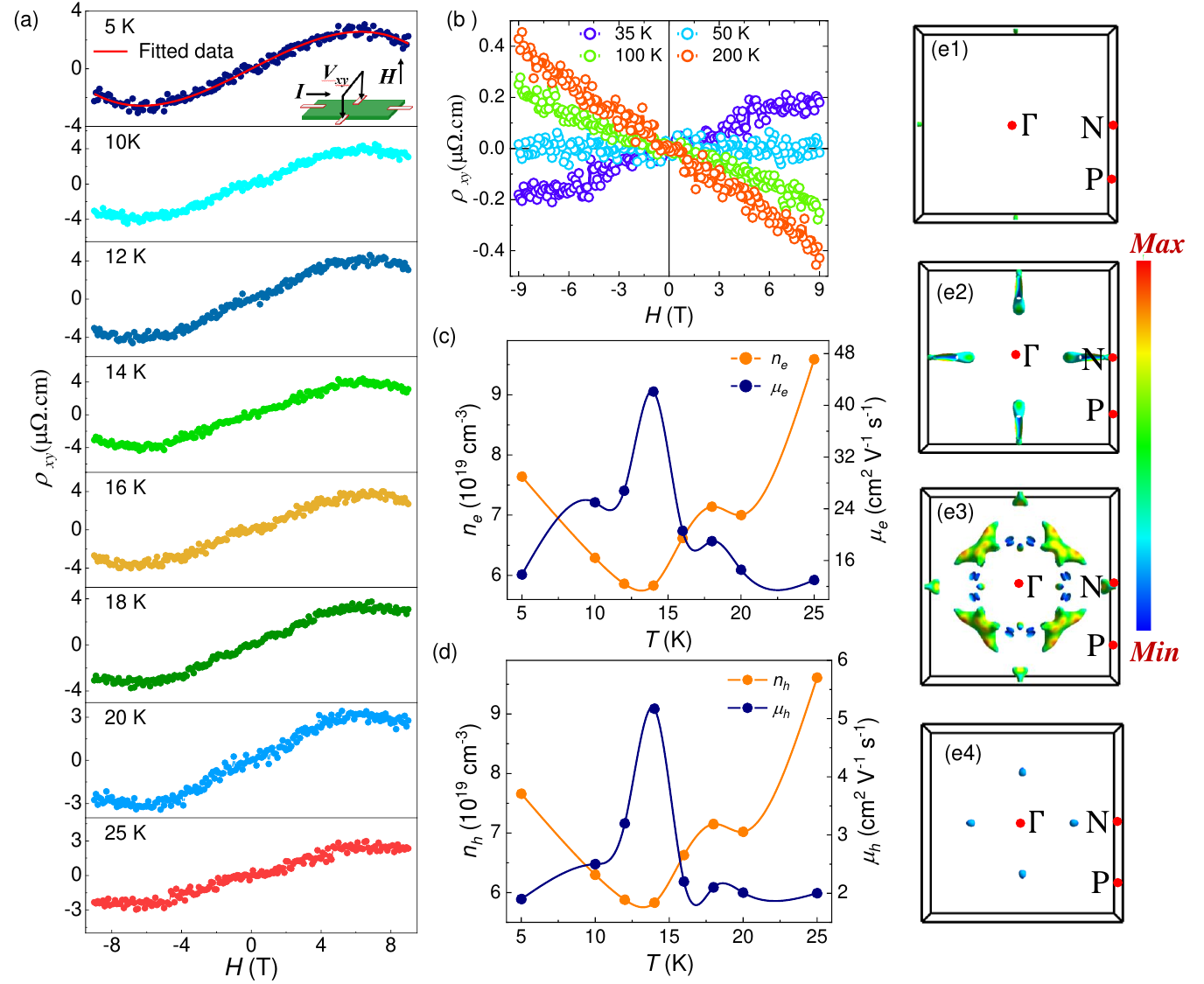}
\caption{(Color online) (a) Field dependence of Hall resistivity ($\rho_{xy}(H)$) of GdGaSi in the tempearature range 5 - 25 K (Inset shows the schematic of Hall geometry). (b) Field dependence of Hall resistivity ($\rho_{xy}(H))$ of GdGaSi in the tempearature range 35 - 200 K. (c), (d) Temperature dependence of carrier density and mobility for electron and hole, respectively. (e1-e4) Fermi surface of the AM state, showing the electron- and hole-like pockets arising from bands crossing the Fermi level.}
\label{Hall}
\end{center}
\end{figure*}
%%%%%%%%%%%%%%%%%%%%%%%%%%%%%%%%%%%%%%%%%%%
%%%%%%%%%%%%%%%%%%%%%%%%%%%%%%%
\begin{figure*}[htb]
    \centering
    \includegraphics[width=16cm, keepaspectratio=true]{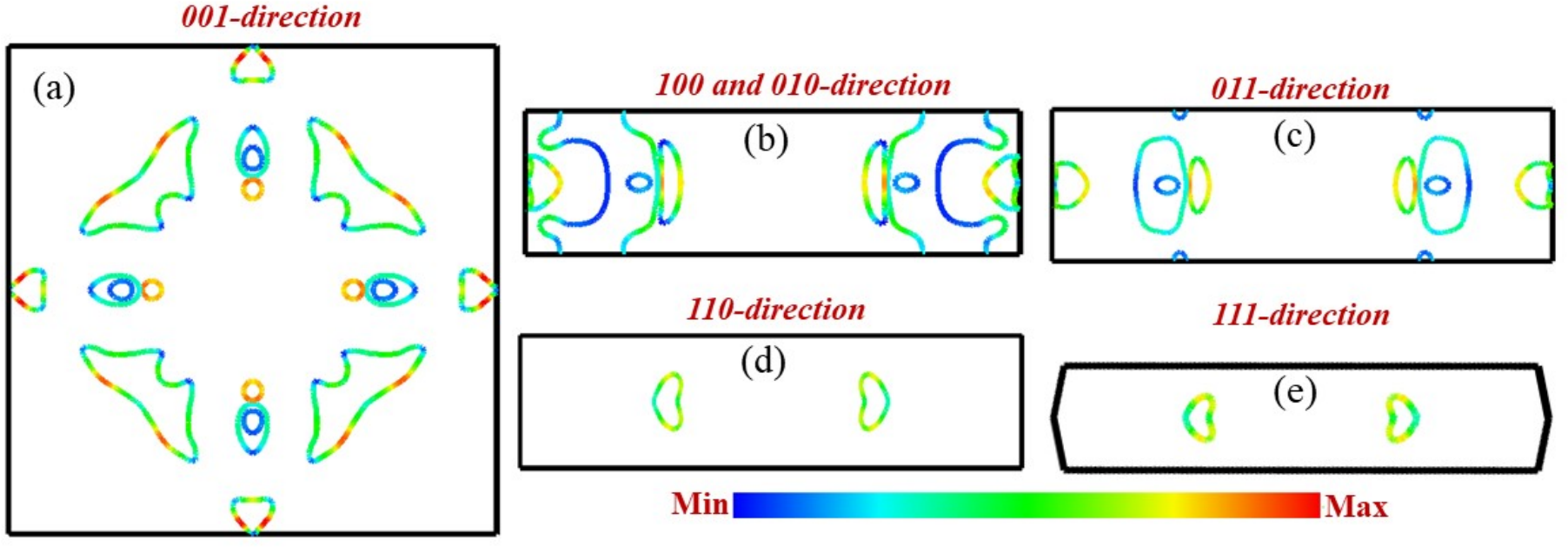}
    \caption{Two-dimensional Fermi surface projections in different crystallographic planes. The color scale represents the relative spectral weight (min-max). }
    \label{2dfs}
\end{figure*}

%%%%%%%%%%%%%%%%%%%%%%%%%%%%%%%

\subsection{Transport and magnetotransport properties}

The temperature-dependent electrical resistivity, $\rho(T)$, of the $\mathrm{GdGaSi}$ single crystal was measured with the current applied along the $ab$-plane ($\rho_{ab}$) and the $c$-axis ($\rho_c$), as illustrated schematically in Fig.~\ref{RT}(a). The corresponding resistivity data are shown in Fig.~\ref{RT}(b). Both $\rho(T)$ curves exhibit metallic behavior, characterized by a gradual decrease in $\rho(T)$ upon cooling, with a moderate anisotropic dependence on the current direction. The residual resistivity ratio, defined as $\mathrm{RRR}=\rho_{300\,\mathrm{K}}/\rho_{3\,\mathrm{K}}$ ($\sim 2$), is moderate for both directions.
\(\rho_{ab}(T)\) exhibits an anomaly at $T_N$, for current applied within the \(ab\)-plane, in agreement with AFM ordering observed in $\chi(T)$ data. While other transition at $T_N'$ is not clearly resolved within the $\rho(T)$ data. On the other hand, the anomaly in \(\rho_{c}(T)\), is hump-shaped and relatively less noticeable. The linear variation of \(\rho(T)\) for both the \textit{ab}-plane and \textit{c}-axis directions suggests dominating electron--phonon scattering at $T>T_N$. 
%In line with the expected weak crystal electric field (CEF) influence for Gd$^{3+}$ ($L = 0$), the linearity of $\rho(T)$, without any slope changes or broad maxima, indicates that CEF-related excitations do not significantly affect the conduction electrons.
Comparison with Gd-based LaPtSi-type compounds, such as GdAlSi \cite{GdAlSi_laha}, shows a similar trend: metallic conduction with subtle slope changes at the AFM transition and moderate anisotropy between in-plane and out-of-plane transport.
The field dependence of the resistivity for current applied along the $ab$-plane and the $c$-axis is shown in the insets (I) and (II) of Fig.~\ref{RT}(b), respectively. The larger magnetoresistance (MR) for $\rho_{ab}$ compared with $\rho_c$ suggests a stronger influence of the applied magnetic field on carrier scattering for current flowing within the $ab$-plane.

%Successively, the resistivity was explored for the applied field ($B$) in two different configurations for the applied magnetic field, (1) Transverse $I\parallel H$ and (2) longitudinal $I\perp H$. The data for both configurations are shown in the figures. Due to their common attributes, the data from different configurations have been discussed together. The resistivity data is measured at various applied fields ($H= 0-7~$T, $\Delta H= 1~$T) in the low temperature regime 2-20 K. The resistivity increases with applied field and the $T_N$ remains invariably present at close to 10 K. Thus a positive magneto-resistance is obtained through out the experimental temperature regime. 

%%%%%%%%%%%%%%%%%%%%%%%%%%%%%%%%%%%%%

%Magnetoresistance (MR) provides insight into carrier scattering and field-induced changes in the magnetic structure of \(\mathrm{GdGaSi}\). 
The field-dependent magnetoresistance (MR) for $I \parallel $\(ab\) plane and $I \parallel $\(c\) axis is shown in Fig.\ref{RT}(c,d) and Fig.\ref{RT}(e,f), respectively, revealing pronounced anisotropy between the two configurations.
For the $I \parallel ab$ configuration, the longitudinal magnetoresistance (LMR) and transverse magnetoresistance (TMR), show a clear field evolution. The MR rises quickly and makes a local peak like anomaly at 3~T, further rises again and approach a saturation above $\sim6$~T. The anomaly close to 3~T could be associated with magnetic reorietation as observed in isothermal $M(H)$ data (see \textcolor{blue}{Fig. S2(c,d)}). These features at intermediate fields ($H\simeq 3~$T) are only present at $T<T_N$, further supporting the role of magnetic reorientation. In this configuration ($I \parallel ab$), the TMR reaches around 3\% at 9~T, whereas the LMR reaches a maximum value of over 8\%. Such behavior points to potential rearrangements of spin correlations that are primarily active inside the basal plane as well as field-induced adjustments of magnetic scattering processes.

On the other hand, for ($I \parallel c$), the MR is very tiny throughout the whole field range, reaching a maximum value $\sim 0.13\%$ at 9~T without saturation. The absence of the signature pattern seen in the $I \parallel ab$ scenario suggests that charge transport along the $c$ axis is far less susceptible to spin rearrangements controlled by magnetic fields.
The strong anisotropic character of electrical transport in \text{GdGaSi} is shown by the MR's remarkable directional dependency.  For $I \parallel c$, the suppressed MR suggests relatively weaker spin-dependent scattering in this direction, whereas the robust response in the $ab$ plane indicates a non-negligible connection between conduction electrons and the underlying magnetic structure.
In Weyl semimetals, negative LMR is often associated with the chiral anomaly effect when the applied magnetic field is parallel to the current ($H\parallel I$) \cite{chiralanomaly_TaAs}. However, no negative LMR was observed in the present $\mathrm{GdGaSi}$ single crystal. It is important to note that the observation of chiral-anomaly-associated negative MR for $H\parallel I$ is not universal among Weyl semimetals \cite{Jadupati,shekhar2015extremely}.

%Overall, these findings highlight the anisotropic electronic and magnetic landscape of \text{GdGaSi}, showing that spin configuration changes generated by magnetic fields primarily affect the in-plane transport channel.
%%%%%%%%%%
\subsection{Hall properties}
Hall resistivity, $\rho_{xy}(H)$, measurements were performed on the GdGaSi single crystal with the $I \parallel$ $ab$ plane and $H\parallel$ $c$ axis in the range of $\pm9~$T, over a wide temperature range across the magnetic transitions, see the Fig.~\ref{Hall}(a,b). A schematic for contact geometry is shown in the inset of Fig.~\ref{Hall}(a). Figure~\ref{Hall}(a) displays the low-temperature Hall response at 5~K $\leq T\leq$ 25 K, while the higher-temperature behavior is shown in Fig.~\ref{Hall}(b).

To eliminate the longitudinal resistivity contribution arising from slight misalignment of the Hall contacts, the measured Hall resistivity was antisymmetrized using the following relation

\begin{equation}
\rho_{xy}(H)=\frac{\rho _{xy}(+H)-\rho _{xy}(-H)}{2}.
\end{equation}

A pronounced nonlinear field dependence of $\rho_{xy}$ is observed up to 35~K, indicating multiband transport. The ordinary Hall coefficient, $R_0$, provides information about the dominant charge-carrier type, with its positive (negative) sign generally indicating hole-like (electron-like) carriers in a single-band approximation. The Hall coefficient remains positive below 35~K, suggesting hole-like carrier dominance in this temperature range. Although the Hall curves remain nonlinear up to 35~K, their overall slope evolves continuously with temperature. At 50~K, $\rho_{xy}$ becomes nearly linear with magnetic field, and at higher temperatures, the Hall slope changes sign and becomes negative, suggesting a crossover toward electron-dominated transport. The later observation is consistent with our previous study on $\mathrm{GdGaSi}$ \cite{GdGaSi}.

%%%%%%%%%%%%%%%%%%%%%%%%%%%%%%%%%%%
\begin{figure*}[t!]
\begin{center}
\includegraphics[width= 0.9\linewidth,angle=0,clip=true]{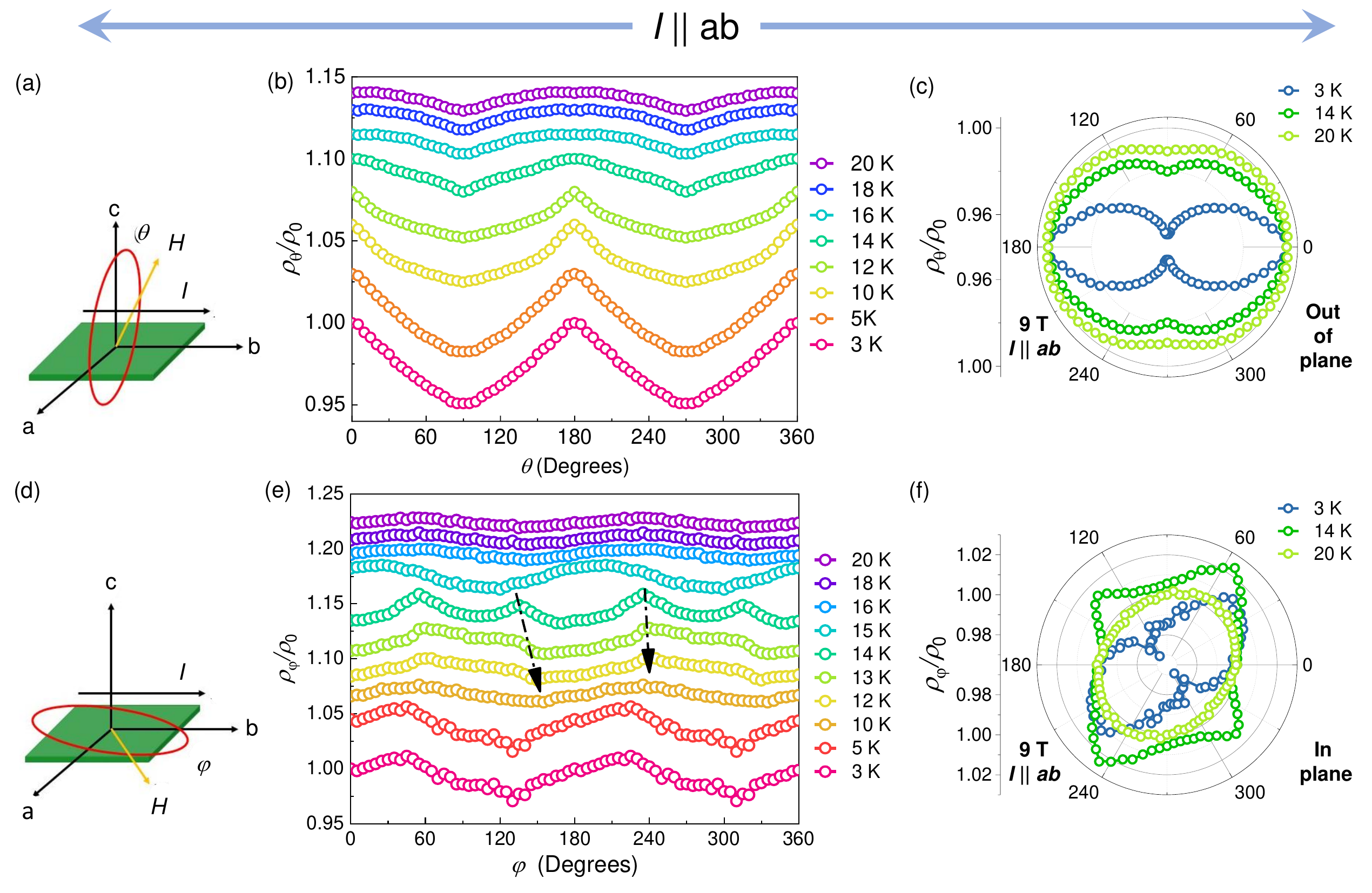}
\caption{(Color online) Angular dependence of the normalized resistivity of the GdGaSi single crystal for different measurement geometries. (a,d) Schematic representations of out of plane and in-plane rotation for current applied along the $ab$-plane ($I\parallel ab$), respectively. (b,e) Angular dependence of the normalized resistivity measured at different temperatures for the corresponding configurations in cartesian coordinates. (c,f) Polar plots of the normalized angular magnetoresistivity at 9~T for different temperatures, showing the out-of-plane and in-plane angular responses, respectively.
}
\label{AMR1}
\end{center}
\end{figure*}
%%%%%%%%%%%%%%%%%%%%%%%%%%%%%%%%%%%%%%%%%%%%%%%%%%%%

The nonlinear field dependence of $\rho_{xy}$ was analyzed using the semiclassical two-carrier model. To obtain reliable fitting parameters, the carrier densities ($n$) and mobilities ($\mu$) were first extracted by fitting the magnetoresistance data and subsequently employed as the initial parameters for fitting $\rho_{xy}$. Within the two-band model, the longitudinal and Hall resistivities are given by

\begin{equation}
\rho_{xx}(H)=
\frac{1}{e}
\frac{\left(n_h\mu_h+n_e\mu_e\right)
+\left(n_h\mu_e+n_e\mu_h\right)\mu_h\mu_eH^2}
{\left(n_h\mu_h+n_e\mu_e\right)^2
+\left(n_h-n_e\right)^2\mu_h^2\mu_e^2H^2},
\label{eq:rhoxx}
\end{equation}

\begin{center}
 and   
\end{center}

\begin{equation}
\rho_{xy}(H)=
\frac{H}{e}
\frac{\left(n_h\mu_h^2-n_e\mu_e^2\right)
+\left(n_h-n_e\right)\mu_h^2\mu_e^2H^2}
{\left(n_h\mu_h+n_e\mu_e\right)^2
+\left(n_h-n_e\right)^2\mu_h^2\mu_e^2H^2},
\label{eq:rhoxy}
\end{equation}

where $n_e$ ($n_h$) and $\mu_e$ ($\mu_h$) denote the electron (hole) carrier density and mobility, respectively, and $e$ is the elementary electronic charge.

A representative fit of data with equation \ref{eq:rhoxy} is shown for 5~K with a red solid line. The extracted electron and hole carrier densities at 5 K are
$n_e = 7.64 \times 10^{19}$ cm$^{-3}$ and
$n_h = 7.66 \times 10^{19}$ cm$^{-3}$,
while the corresponding mobilities are
$\mu_e = 13.85$ cm$^{2}$V$^{-1}$s$^{-1}$ and
$\mu_h = 1.90$ cm$^{2}$V$^{-1}$s$^{-1}$, respectively.
The carrier densities are of the order of $10^{19}$--$10^{20}$ cm$^{-3}$, characteristic of semimetallic systems, and are comparable to those reported for other members of this family \cite{Xu2022, Piva_2025, PrAlSi_}, while two order less than other topological semimetals \cite{Gautam_2026, Hari_2}. It is noteworthy that the electron mobility is nearly one order of magnitude higher than the hole mobility ($\mu_e> \mu_h$). The substantially higher mobility of electrons enables them to contribute more effectively to charge transport, thereby supporting the gradual dominance of electron-like carriers at elevated temperatures, as evidenced by the sign reversal of the Hall coefficient.
Similar nonlinear $\rho_{xy}(H)$ has been reported in isostructural such as $\mathrm{PrAlSi}$ and $\mathrm{GdAlSi}$. While the Hall response in $\mathrm{GdAlSi}$ was analyzed using a single-band model, a two-band model was employed for $\mathrm{PrAlSi}$ to extract the electron and hole carrier densities and mobilities \cite{GdAlSi_laha,PrAlSi_}. 
%In the present study, we employ a two-band model to analyze the nonlinear Hall resistivity of $\mathrm{GdGaSi}$ and extract the corresponding carrier densities and mobilities. 

Interestingly, unlike $\mathrm{GdAlSi}$ and other related compounds \cite{Gong2024_CeGaSi,GdAlSi_laha,SWAMI2025173022}, where hole-like carriers dominate transport over the temperature range of 2--300~K without a sign reversal of the Hall coefficient, $\mathrm{GdGaSi}$ exhibits a temperature-induced sign reversal, indicating a crossover from hole-dominated to electron-dominated transport.
The temperature evolution of the extracted carrier densities and mobilities is summarized in Fig.~\ref{Hall}(c,d). It is observed that both the electron and hole mobilities increase gradually with temperature up to the magnetic transition and subsequently decrease abruptly above the transition. 
In contrast, the carrier densities exhibit the opposite trend. The correlated evolution of carrier density and mobility highlights the influence of magnetic ordering on the electronic transport properties of $\mathrm{GdGaSi}$ through changes in carrier scattering and the underlying electronic structure, and alligns with the previous study \cite{GdGaSi}. The theoretical results further support the multiband nature of conduction, as shown in Fig.~\ref{Hall}(e1--e4).

%%%%%%%%%%%%%%%%%%%%%%%%%%%%%%%%%%%%%%%%%%%%%%%%%%%%%

\subsection{Fermi surface topology}
We computed the 3D Fermi surfaces (FSs) and analyzed the corresponding band crossings at the Fermi level for both spin-up and spin-down channels, as shown in \textcolor{blue}{Fig.~S8(a-h)}. The FSs show that the first two surfaces originate from hole-type charge carriers, with the corresponding bands crossing the Fermi level from the valence band (VB) to the conduction band near the $N$ point and along the $\Gamma$--$N$ and $\Gamma$--$Z$ directions. These FSs are highlighted by magenta and blue colors for the spin-up channel and red and green for the spin-down channel in \textcolor{blue}{Fig.~S7(a,b)}. In contrast, the last two FSs correspond to electron-type carriers, with the corresponding bands crossing the Fermi level from the conduction band to the valence band near the $N$ point and along the $\Gamma$--$N$ path. These are indicated by red and green bands for the spin-up channel and magenta and blue for the spin-down channel.

These results demonstrate the coexistence of both electron and hole pockets at the Fermi level. Notably, the relatively larger size of the hole pockets suggests a larger contribution from hole-type carriers, consistent with the experimentally observed Hall resistivity. Furthermore, the carrier density in \(\mathrm{GdGaSi}\) is highly sensitive to the position of the Fermi level, such that even a small shift in the Fermi energy, potentially arising from variations in the Ga/Si stoichiometric ratio, can lead to a substantial change in the carrier density \cite{PrAlSi2}. A clear asymmetry between the FSs of the spin-up and spin-down channels is observed, as shown in \textcolor{blue}{Fig.~S8}, arising from altermagnetic spin splitting at the Fermi level. The Fermi surface of the spin-up channel is shown in Fig.~\ref{Hall}(e1--e4). The calculated FS properties reveal multiple pockets with distinct dimensionalities and carrier velocities. The second FS consists of small pockets with a high carrier velocity of $3.025 \times 10^{5}\ \mathrm{m/s}$, indicating a three-dimensional (3D) character. The third FS comprises multiple pockets, including four large butterfly-shaped pockets, four intermediate-sized pockets, and several smaller pockets, with corresponding carrier velocities of $4.898 \times 10^{5}$, $4.463 \times 10^{5}$, and $2.320 \times 10^{5}\ \mathrm{m/s}$, respectively, confirming its 3D nature. In contrast, the fourth FS consists of four pockets with a carrier velocity of $3.589 \times 10^{5}\ \mathrm{m/s}$ and exhibits a quasi-two-dimensional (2D) character, predominantly oriented along the $(0,0,1)$ direction.  Overall, the coexistence of 2D and 3D FS pockets, together with a wide range of carrier velocities, highlights the anisotropic nature of electronic transport in the system.

Next, we computed the FS projections along different crystallographic directions, as shown in Fig.~\ref{2dfs}. The projected FS cross sections exhibit pronounced directional anisotropy, with distinct geometrical features depending on the projection direction. In particular, the $[001]$ projection [Fig.~\ref{2dfs}(a)] exhibits characteristic butterfly-like FS features arranged in an overall fourfold pattern, reflecting the underlying $C_{4z}$ rotational symmetry of the tetragonal lattice. In contrast, the projections along the $[100]/[010]$, $[011]$, $[110]$, and $[111]$ directions [Figs.~\ref{2dfs}(b)--(e)] display markedly different FS geometries, ranging from elongated and curved contours to smaller, spatially separated pockets. These variations highlight the pronounced directional dependence of the FS cross sections and provide further evidence of the anisotropic electronic structure. Such anisotropic FS geometry provides a natural electronic-structure basis for direction-dependent charge transport and is consistent with the experimentally observed angular magnetoresistivity (AMR).

%%%%%%%%%%%%%%%%%%%%%%%%%%%%%%%%%%%%%%%%%%%%%%%%%%%%%%%%%%%%
\begin{figure*}[t!]
\begin{center}
\includegraphics[width= 0.9\linewidth,angle=0,clip=true]{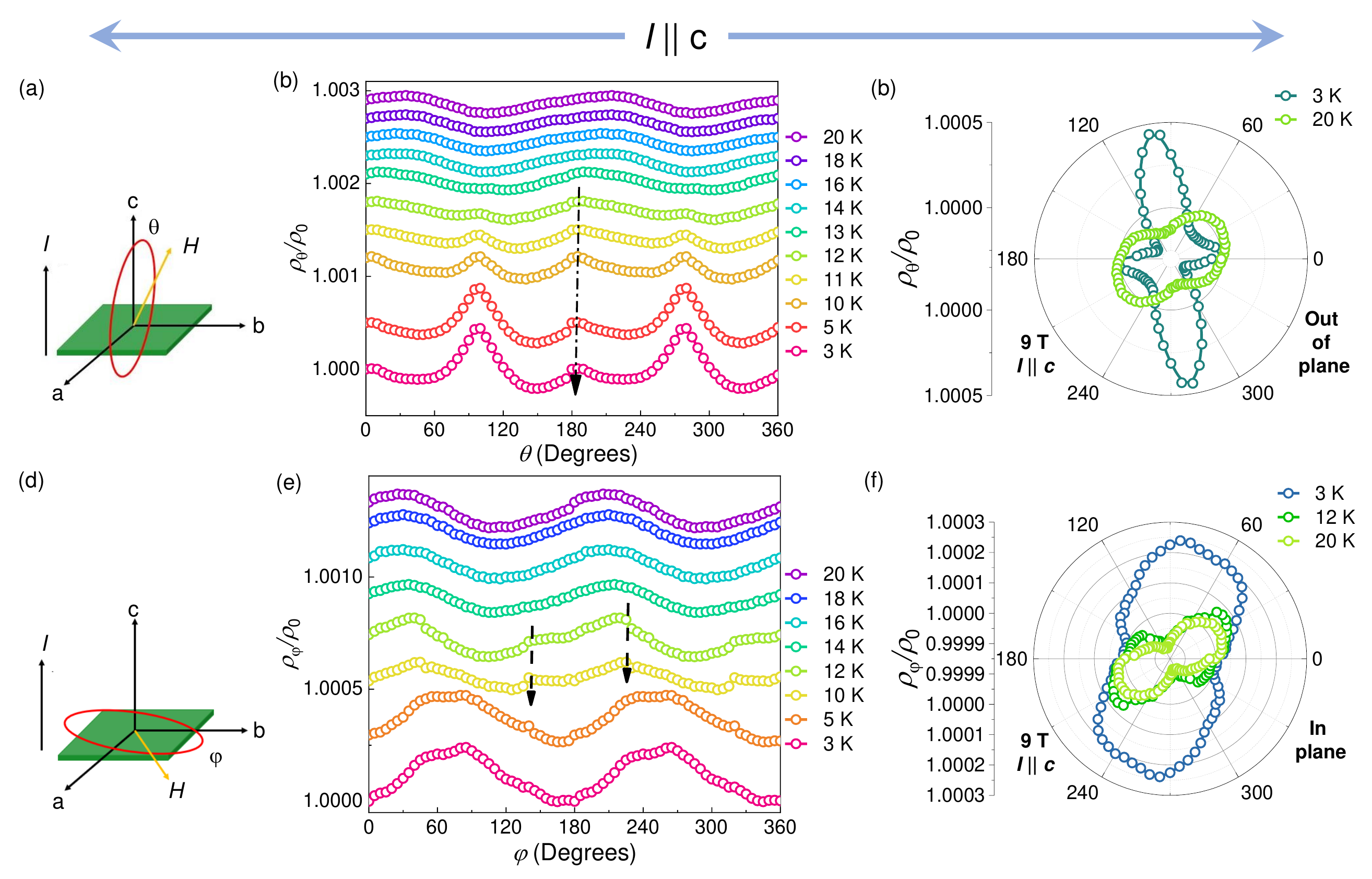}
\caption{(Color online) Angular dependence of the normalized resistivity of the GdGaSi single crystal for different measurement geometries. (a,d) Schematic representations of out of plane and in-plane rotation for current applied along the $c$-axis ($I\parallel c$), respectively. (b,e) Angular dependence of the normalized resistivity measured at different temperatures for the corresponding configurations in cartesian coordinates. (c,f) Polar plots of the normalized angular resistivity at 9~T for different temperatures, showing the out-of-plane and in-plane angular responses, respectively.}
\label{AMR2}
\end{center}
\end{figure*}

\subsection{Angular variation of magnetoresistivity}

For the plate-shaped single crystal investigated in this study, the current was applied in two configurations: within the $ab$-plane, perpendicular to the $c$-axis ($I\parallel ab$), and along the $c$-axis ($I\parallel c$). The corresponding measurement geometries are schematically illustrated in Figs.~\ref{AMR1}(a,d) and \ref{AMR2}(a,d), respectively.  
The obtained angular variation of MR data is discussed for both current directions separately, as follows.

\subsubsection{$\textbf{I} \parallel \textbf{ab}$}

Angular magnetoresistivity (AMR=  $\rho(\theta, H)$) is measured of resistivity as function of rotation angle ($\theta$) for a constant applied field ($H$). For $I \parallel ab$, the field can be rotated in the perpendicular to the current direction ($H\perp I$), while in other configuration i.e. in-plane rotation the field is rotated from perpendicular to parallel with the current direction. The rotation angles are defined as $\theta$ and $\phi$, and shown in the schematics for both configurations see the Fig.\ref{AMR1}(a) and (d).

%%%%%%%%%%%%%%%%%%%%%%%%%%%%%%%%%%%%%%%%%%%%%%%%%%%%
We have measured AMR at various fields at distinct temperatures 10~K and 14~K, the data is shown and discussed in the \textcolor{blue}{Fig.~S12} of the \textcolor{blue}{Supplementary material}. Here, we show angular variation of resistivity ($\rho$) at different temperatures from 3~K to 20~K, for applied field $H=$9~T. For comparative presentation of AMR data, we have normalized the $\rho(\theta)$ by resistivity at $\theta=$0$\degree$, i.e. ($\rho(\theta)/\rho(0)$). Further, the data for each successive temperature are stacked along y-axis for clearer representation.
As shown in the Fig.\ref{AMR1}(b), the ($\rho(\theta)/\rho(0)$) has two-fold angular dependence. Although, the folding of $\rho(\theta)$ remain two-fold across the magnetic transition from paramagnetic to antiferromagnetic phase. The overall feature have a change in sharpness, which shifted from 90$\degree$ to 180$\degree$ from para to AFM phase. With lowering in temperature in the AFM phase, the amplitude of AMR increases. This information is more clearly visible in polar plots, shown in Fig.\ref{AMR1}(c), for selective temperatures. For other temperatures, the plots are presented in the \textcolor{blue}{Fig. S9 (a)} of the \textcolor{blue}{Supplementary material}.

For the other set of measurements, the field was rotated on the ab-plane and obtained data is shown in the Fig. \ref{AMR1}~(e). It has resulted in the continuous changes from two-fold (oval-shaped) in paramagnetic to four-fold symmetry close to magnetic transition at $T=$14~K. On further lowering the temperature, the two-foldness is gradually reattained at 3~K, still the minute component of four-fold symmetry is remained in AMR at 3~K. Though the two fold componant is dominantly present in away from the $T_N$, the nature can be easily distinguished in the polar plots (see Fig. \ref{AMR1} (f)).
The polar plots for the other temperatures with applied field of 9~T are performed. The angular dependence of the normalized resistivity, $\rho(\phi)/\rho(0)$, was further investigated at a constant temperature under different applied magnetic fields ranging from 3 to 9~T ($\Delta H =$2~T). These results are presented in the \textcolor{blue}{Fig.~S9 (b) and Fig.~S11 (a)} of the \textcolor{blue}{Supplementary materials}, respectively.

%\textbf{$\rho(a~\theta~b)$}, while discussing $\rho(\theta)$ data, it is important to recall that noncollinear magnetic structures have been observed in SmAlSi, an isostructural compound of our material.

%%%%%%%%%%%%%%%%%%%%%%%%%%%%%%%%%%%%%%
%%%%%%%%%%%%%%%%%%%%%%%%%%%%%%%
\begin{figure*}[htb]
    \centering
    \includegraphics[width=16cm, keepaspectratio=true]{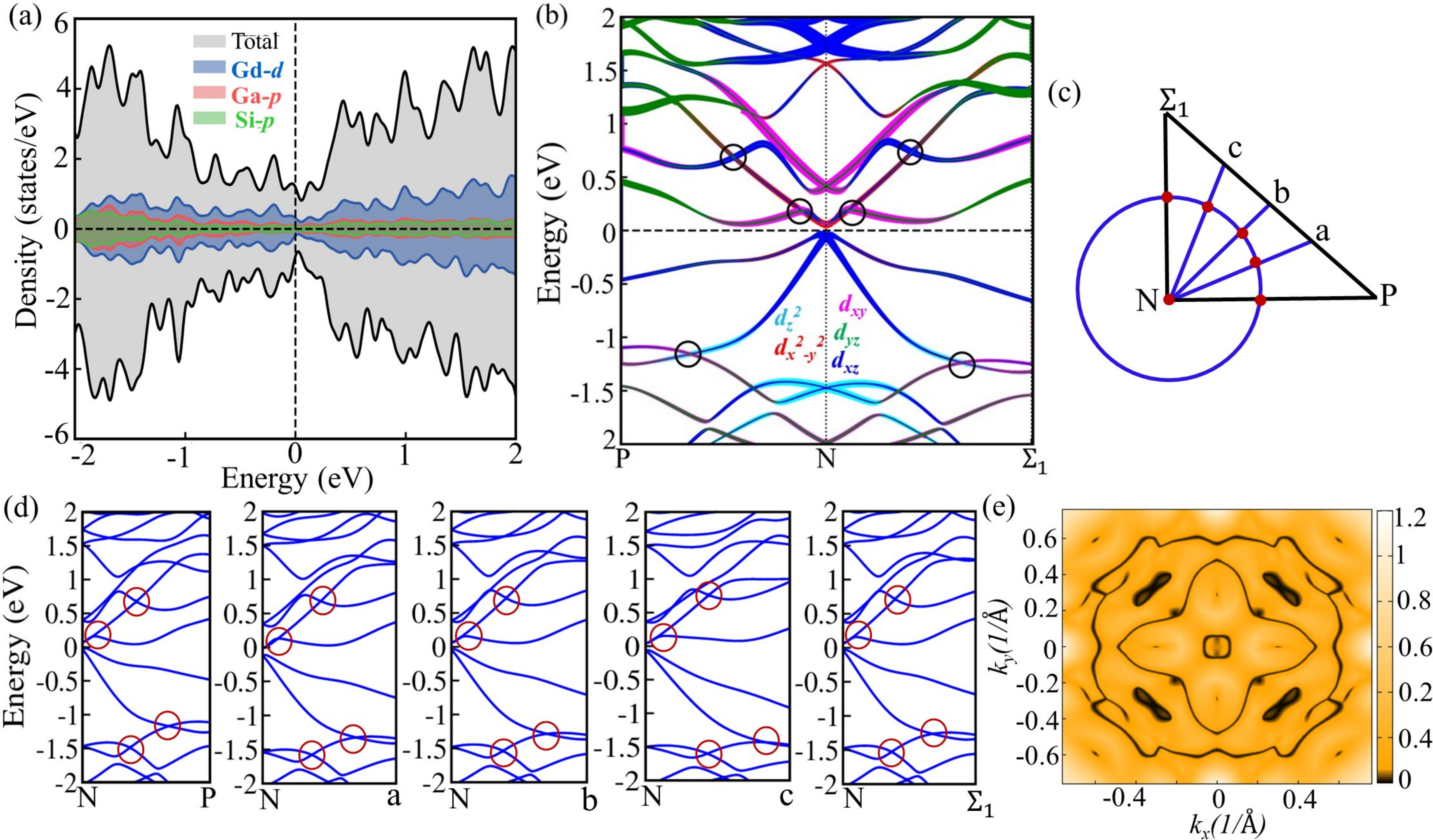}
\caption{(a) Total and projected density of states. (b) Projected band structure highlighting the relevant band-crossing points, along with orbital contributions and hybridization among Gd-$d$ orbitals. (c) Schematic illustration of the nodal-line features, where points a--c are equally spaced between the high-symmetry points P and $\Sigma_1$. (d) Electronic band structure along the indicated $k$-paths, with red circles marking the continuous band-crossing points. (e) Energy-gap plane depicting the nodal-ring dispersion.}
    \label{nl1}
\end{figure*}
%%%%%%%%%%%%%%%%%%%%%%%%%%%%%%%%

%%%%%%%%%%%%%%%%%%%%%%%%%%%%%%%
\begin{figure*}[htb]
    \centering
    \includegraphics[width=13cm, keepaspectratio=true]{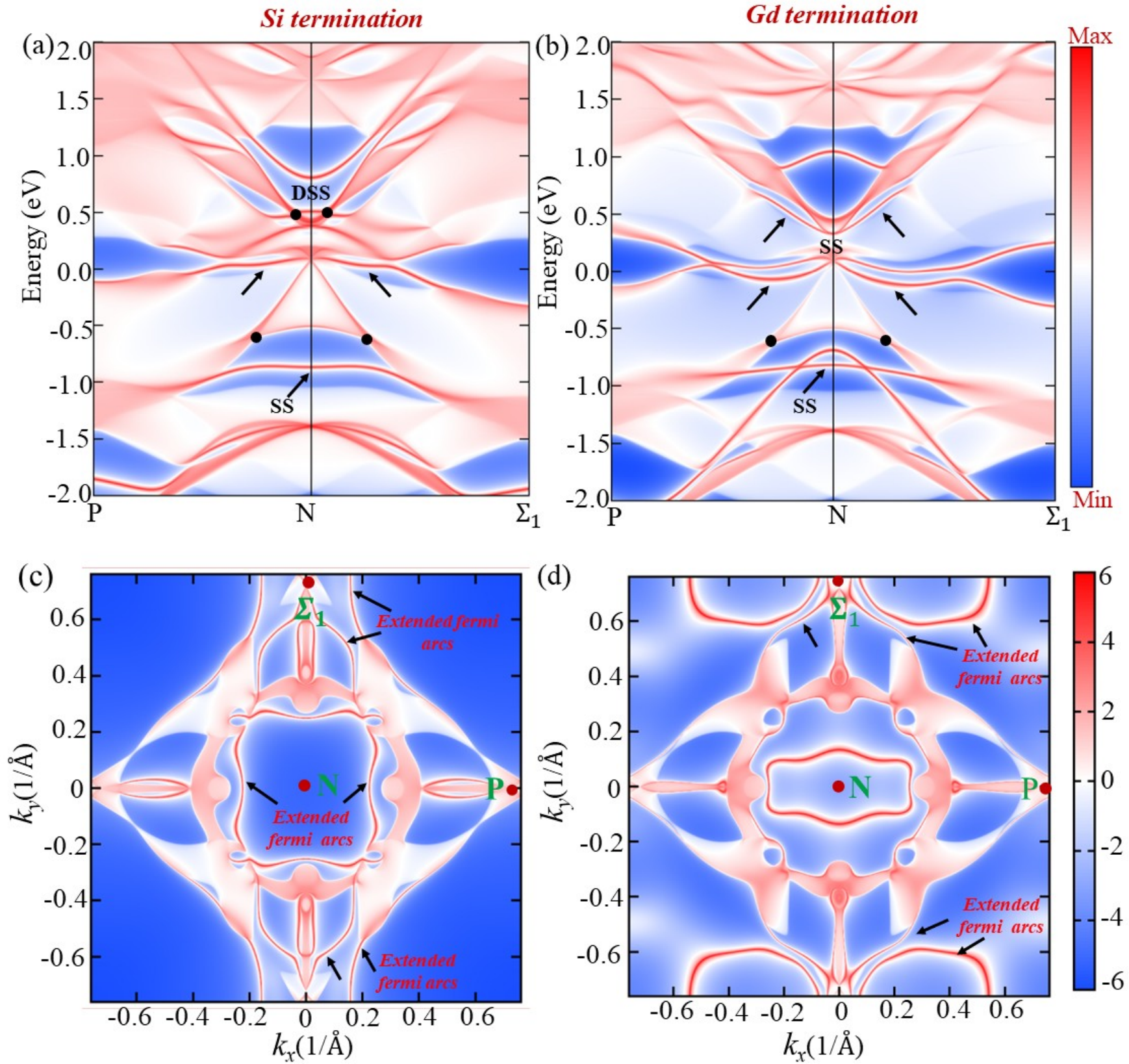}
\caption{Surface Green's function of the GdGaSi (001) surface for the Si-terminated surface (a) and the Gd-terminated surface (b). (c,d) Corresponding Fermi-surface contours in the spin-up channel.}
    \label{gdss}
\end{figure*}
%%%%%%%%%%%%%%%%%%%%%%%%%%%%%%%%

%%%%%%%%%%%%%%%%%%%%%%%%%%%%%%%%
\subsubsection{$\textbf{I} \parallel \textbf{c}$}

Next set of experiments were performed for $I \parallel c$ having rotating field of $H$= 9~T in out-of plane geometry, rotation angle is defined as $\theta$.
In this configuration, the field rotates always in the perpendicular to the current direction ($H\perp I$). For clear visualization, the $\rho(\theta)/\rho(0)$ data for each temperature have stacked along the y-axis, see Fig.\ref{AMR2}(b). There is evolution in AMR data from two-fold in paramagnetic (20~K) to four-fold in AFM state (14~K). Within AFM phase, the amplitude of four-fold symmetrical component increases with lowering temperature, visible below 14~K. The arrows in the Fig.\ref{AMR2}(b) indicate the positions of peaks and their evolution with temperature. Such foldings are clearly distinguishable in polar plots for 3~K and 20 ~K (see in the Fig.\ref{AMR2}(c)).  
Additionally, the angular dependence was measured at different temperatures under applied fields of 9~T. These results are presented in the \textcolor{blue}{Fig.~S10 (a)} of the \textcolor{blue}{Supplementary information}.

When the field is rotated in the ab-plane, data shown in the Fig.~\ref{AMR2} (e-f). There is two-fold component is majorly present at all measured temperatures across the transition, while a weak four-fold is added close to 12~K. In the paramagnetic regime, the peak of AMR lies close to ($\phi=$) 45$\degree$, which get flatten in the ordered magnetic states ($T<T_N$) and one additional peak is gradually generated and shifted to 90$\degree$, these systematic shifts are highlighted by arrows to trace them. Such an evolution with temperature is also evident from polar plots.
The temperature dependent gradually modulations in the oscillation and amplitudes suggest the weakening of magnetic correlations and magnetocrystalline anisotropy. The polar plot representations in Fig.\ref{AMR2}(f) at $3\text{ K}$, $12\text{ K}$, and $20\text{ K}$ clearly illustrate the evolution from a well-defined anisotropic pattern at low temperatures to a suppressed response at elevated temperatures, consistent with the thermal melting or reduction of anisotropic spin-scattering contributions. The polar plots for the other temperatures with applied field of 9~T are performed. The angular dependence of the normalized resistivity, $\rho(\phi)/\rho(0)$, was further investigated at a constant temperature under different applied magnetic fields ranging from 3 to 9~T ($\Delta H =$2~T). These results are presented in the \textcolor{blue}{Fig.~S10 (b) and Fig.~S11 (b)} of the \textcolor{blue}{Supplementary materials}, respectively.

%%%%%%%%%%%%%%%%%%%%%%%%%%%%%%%%

\begin{figure*}
    \centering
    \includegraphics[width=0.9\linewidth]{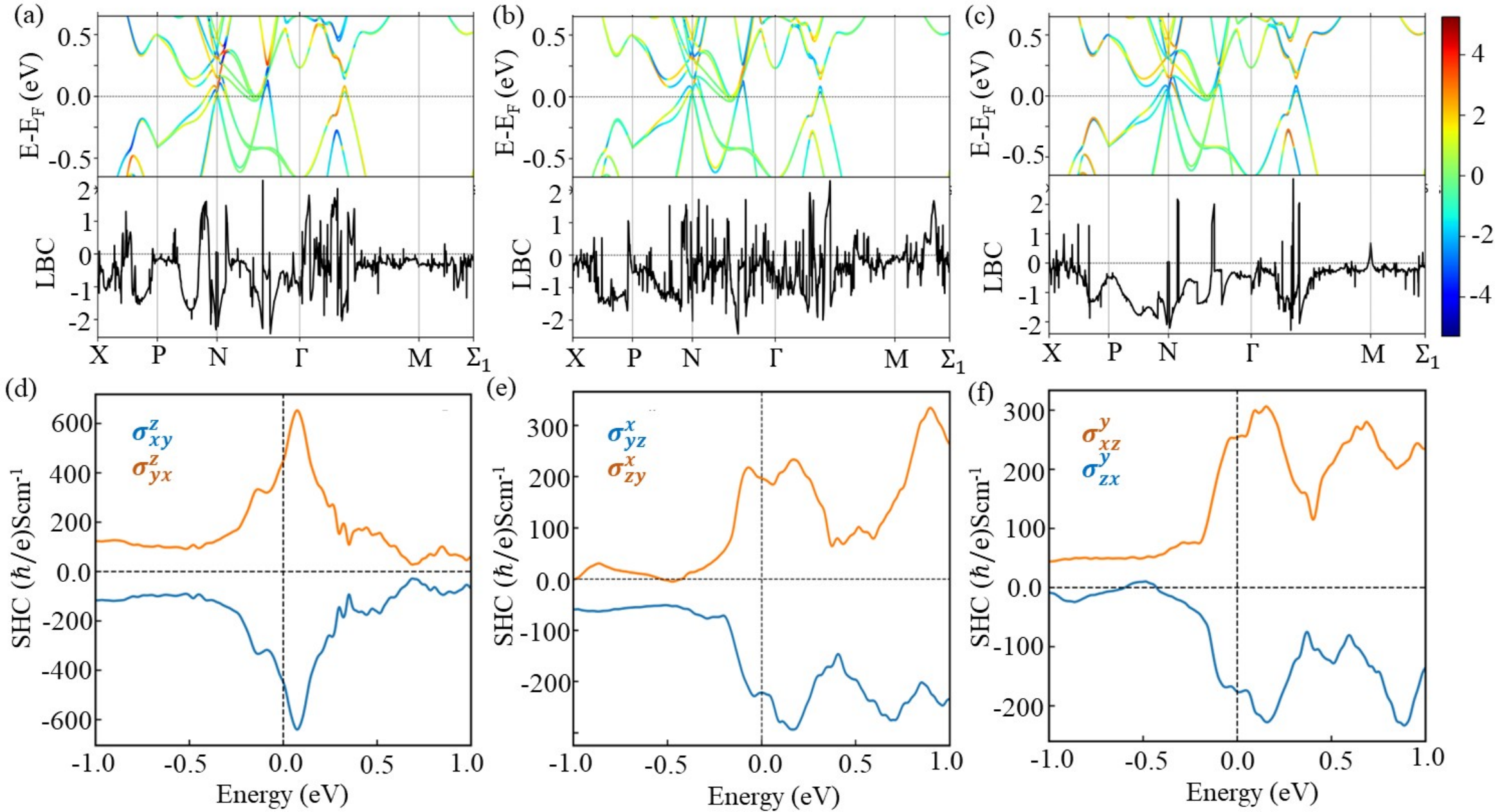}
    \caption{Spin Hall response of GdGaSi in the presence of spin--orbit coupling (SOC). 
(a--c) Band-projected and $k$-resolved spin Berry curvature (SBC) along the 
high-symmetry path, together with the corresponding logarithmic spin Berry 
curvature (LBC), defined as 
$\mathrm{LBC}=\log_{10}\left|\Omega_{ij}^{k}(\mathbf{k})\right|$. 
(d--f) Energy-dependent spin Hall conductivity (SHC) tensor components 
$\sigma_{ij}^{k}$ as a function of energy relative to the Fermi level.}
    \label{spn1}
\end{figure*}
%%%%%%%%%%%%%%%%%%%%%%%%%%%

%%%%%%%%%%%%%%%%

\section{Topological features: Weyl crossings and surface states}

We identify several band-crossing points near the Fermi level along the $P$--$N$--$\Sigma_1$ high-symmetry path, as highlighted by black circles in Fig.~\ref{nl1}(b), arising from strong orbital hybridization. In particular, pronounced mixing occurs between the Gd $d_{x^2-y^2}$ and $d_{xz}$ orbitals at crossings close to the Fermi level, as well as between the $d_{xy}$ and $d_{x^2-y^2}$ orbitals approximately 0.5~eV above it. These crossings are protected by the mirror symmetries $M_y$, $M_{xy}$ and $M_{x\bar{y}}$ with the involved bands carrying opposite mirror eigenvalues $\pm1$, suggesting the formation of nodal-line features in momentum space. Upon inclusion of SOC, the hybridization leads to band inversion, indicating the emergence of nontrivial topological phases.

To further confirm the existence of nodal-line features in the absence of SOC, we examine multiple evenly spaced momentum paths connecting the $P$ and $\Sigma_1$ points, as illustrated in Fig.~\ref{nl1}(c). The corresponding band dispersions [Fig.~\ref{nl1}(d)] consistently exhibit similar crossings along the $P$--$N$/a/b/c/$\Sigma_1$ paths. Four distinct crossing points persist along all such trajectories, forming a continuous nodal-ring dispersion protected by the mirror symmetries. Additional evidence is provided by gap-plane calculations reveal closed zero-gap contours corresponding to nodal rings, as shown in Fig.~\ref{nl1}(e). The topological character of these nodal-line states is confirmed by evaluating the Berry phase along a closed loop encircling the nodal line~\cite{Hyart2018DiracLine}. A quantized Berry phase of $\pi$ is obtained, establishing the presence of a topologically nontrivial nodal-line semimetal phase in GdGaSi.

The spin-up surface spectral function exhibits a pronounced dependence on the
surface termination, reflecting the distinct atomic environments and surface
potentials of the Si- and Gd-terminated surfaces. In both terminations, the
bright red features correspond to surface states (SS), whereas the diffuse
blue regions represent the projected bulk states. For the Si-terminated
surface [Fig.~\ref{gdss}(a)], a prominent drumhead-like surface state (DSS)
associated with the projected nodal-line states is observed near the $N$ point,
along with additional surface-state features near the Fermi level and around
$-1$~eV. For the Gd-terminated surface [Fig.~\ref{gdss}(b)], the surface-state
dispersion and spectral weight are substantially modified, with distinct
surface-state features appearing near the Fermi level and in the occupied
energy region around $-1$~eV. These termination-dependent differences arise
from the distinct surface potentials and local atomic environments of the two
terminations. The corresponding Fermi-surface contours for the spin-up
channel [Fig.~\ref{gdss}(d)] exhibit closed surface-state contours around the
projected nodal-line region, consistent with the underlying nodal-line
topology and associated drumhead-like surface states.

The spin-down surface electronic structures, shown in
\textcolor{blue}{Fig.~S14}, exhibit surface-state dispersions and
Fermi-surface contours that differ from those of the spin-up channel,
reflecting the momentum-dependent spin splitting of the altermagnetic
electronic structure. The distinct surface-state features for the two spin
channels further demonstrate the spin-dependent character of the surface
electronic structure. The corresponding Fermi-surface contours also retain
closed surface-state features, without the extended Fermi-arc features that
emerge upon inclusion of SOC. 

The nodal ring along the $P$--$N$--$\Sigma_1$ direction is protected by
mirror symmetries in the absence of SOC. Upon inclusion of SOC, the coupling
between the spin and spatial degrees of freedom modifies these symmetry
constraints for the AFM1 state with moments along $[010]$, lifting the
protection of the nodal ring and opening a gap along the former nodal-line
manifold. The resulting band structure hosts isolated Weyl points in the
vicinity of the gapped nodal ring, which remain protected as topological
point degeneracies with nonzero chirality. In total, twenty pairs of Weyl
points with opposite chiralities are identified in the bulk Brillouin zone,
as summarized in \textcolor{blue}{Table~S2-S3}.

Upon inclusion of SOC, the surface electronic structure is modified as the
spin channels are no longer strictly decoupled. The surface states (SSs) become more prominent for different surface terminations, as shown in \textcolor{blue}{Fig.~S15(a,b)}, with increasingly distinct surface spectral features. The corresponding
Fermi-surface contours in the $k_z=0$ plane are shown in
\textcolor{blue}{Fig.~S15(c,d)}. For the Si-terminated surface
[Fig.~\textcolor{blue}{S15(c)}], extended Fermi-arc-like features emerge
around the projected $N$ point and extend toward the $P$ and $\Sigma_1$
directions. The Gd-terminated surface [Fig.~\textcolor{blue}{S15(d)}]
likewise exhibits extended Fermi-arc-like features, although their shapes
and spectral intensities differ from those of the Si-terminated surface.
These termination-dependent variations arise from the different surface
potentials and local atomic environments. The persistence of the extended
Fermi-arc-like features for both surface terminations indicates that the
topological surface states are robust against the choice of surface
termination. These surface-state features provide experimentally
accessible signatures of the underlying bulk topology that can be
investigated using angle-resolved photoemission spectroscopy (ARPES).

\section{Spin Berry curvature driven spin Hall conductivity}

To further explore the spintronic relevance of this topological system, we investigate its spin Hall conductivity (SHC) and assess its potential for charge-to-spin conversion in antiferromagnetic spintronic devices.

The microscopic origin of the spin Hall response in GdGaSi can be
traced to the electronic states in the vicinity of the Fermi level.
Figures~\ref{spn1}(a)--(c) show the spin-Berry-curvature (SBC)-projected
band structures for the three pairs of SHC tensor components. Several
near-degenerate bands and SOC-induced avoided crossings occur around
$E_F$, where the small interband energy separation enhances the
interband contribution to the SBC [\textcolor{blue}{ see Eq.2 of SI}]. Consequently,
pronounced positive and negative SBC features emerge along the
high-symmetry directions, particularly in the vicinity of the band
crossings and avoided crossings. These sharply varying SBC
contributions provide the microscopic origin of the substantial SHC
observed in GdGaSi.

The resulting energy-dependent SHC tensor components are presented in
Figs.~\ref{spn1}(d)--(f). Consistent with the anisotropic electronic
structure and magnetic symmetry of GdGaSi, six symmetry-allowed
components are obtained, namely
$\sigma_{yz}^{x}$, $\sigma_{zy}^{x}$,
$\sigma_{xz}^{y}$, $\sigma_{zx}^{y}$,
$\sigma_{xy}^{z}$, and $\sigma_{yx}^{z}$. At the Fermi level, their
values are $-221.64$, $196.91$, $254.37$, $-176.46$, $-448.25$, and
$448.59\,(\hbar/e)\,\mathrm{S\,cm^{-1}}$, respectively. The dominant
response is associated with the $z$-polarized spin-current components,
$\sigma_{xy}^{z}$ and $\sigma_{yx}^{z}$, which exhibit magnitudes of
$448.25$ and $448.59\,(\hbar/e)\,\mathrm{S\,cm^{-1}}$ at $E_F$.
Moreover, these components reach maximum magnitudes of $640.29$ and
$653.15\,(\hbar/e)\,\mathrm{S\,cm^{-1}}$ at
$E-E_F=0.073$~eV, respectively. The remaining tensor components also
display pronounced energy dependence, reaching maximum magnitudes of
$293.51$, $334.10$, $306.57$, and $233.48\,(\hbar/e)\,\mathrm{S\,cm^{-1}}$
for $\sigma_{yz}^{x}$, $\sigma_{zy}^{x}$,
$\sigma_{xz}^{y}$, and $\sigma_{zx}^{y}$, respectively. These values are comparable to, and in some cases higher than, those reported for AFM systems \cite{zhang2014spin,Zhang2016IrMn3,Novakov2023CompositeSHC,Menai2025MnPt}.

The substantial variation of the SHC across the investigated energy
window further demonstrates its sensitivity to the electronic states
near the Fermi level. In particular, the pronounced peaks and sign
changes in Figs.~\ref{spn1}(d)--(f) reflect the energy-dependent
contribution of the near-$E_F$ electronic states to the spin Berry
curvature. Thus, moderate chemical-potential or carrier-density
tuning can provide an effective means of manipulating the magnitude
and anisotropy of the spin Hall response. The combination of sizable
SHC, strong tensorial anisotropy, and energy tunability highlights
GdGaSi as a promising platform for controllable spin-current
generation and charge-to-spin conversion.

\section{Conclusions}

In summary, we combine first-principles calculations with single-crystal magnetization and magnetotransport measurements to investigate noncentrosymmetric $\mathrm{GdGaSi}$. Density functional theory predicts non-relativistic spin splitting (NRSS) up to $\sim 146\text{ eV}$ near the Fermi level, multiple Weyl crossings, termination-dependent surface states with twenty Weyl points of opposite Chern numbers and extended Fermi arcs, and a substantial spin Hall conductivity (SHC) driven by spin Berry curvature. Experimentally, $\mathrm{GdGaSi}$ exhibits successive antiferromagnetic transitions at $T_{\mathrm{N}} = 16.1\text{ K}$ and $T'_{\mathrm{N}} = 15.4\text{ K}$ with nearly isotropic susceptibility ($\chi_c/\chi_{ab} \approx 1$), metallic conduction with low residual resistivity ratios, and positive magnetoresistance of $3\%$ ($H \parallel c$) and $8\%$ ($H \parallel ab$) for $I \parallel ab$. Across $T_{\mathrm{N}}$, angular-dependent magnetoresistance shifts from predominantly two-fold (in paramagnetic regime) to four-fold symmetry (in ordered state), pointing to magnetic ordering-driven electronic-structure reconstruction consistent with two-fold and four-fold Fermi surface pockets. The modulation in the Fermi surfaces due to AFM ordering is supported by DFT calculations. Nonlinear low-temperature Hall resistivity and a temperature-driven Hall sign reversal between hole- and electron-dominated regimes further confirm multiband conduction involving both electron and hole pockets. Together, these results establish single-crystalline $\mathrm{GdGaSi}$ as a promising platform linking noncentrosymmetric magnetism, multiband transport, spin Berry curvature, and candidate Weyl/altermagnetic physics, motivating spin-resolved ARPES and quantum oscillation studies to probe its electronic topology directly.

%\begin{figure}[t!]
%\includegraphics[width=.98 \columnwidth,angle=0,clip=true]{Fig. 6.pdf}
%\caption{(Color online) The magnetic susceptibility as a function of temperature in zero-field-cooling (ZFC) and field-cooling (FC) at an applied field of (a) 1 kOe and (c) 20 kOe, inset shows the plot for the enlarged view of bifurcation in ZFC and FC data. Inverse susceptibility as a function of temperature for the applied field of (b) 1 kOe and (d) 20 kOe, fitted with the modified C-W model \hyperref[MCW]{equation 2}, shown by a blue solid line.}
%\label{Fig. 6}
%\end{figure}

%%%%%%%%%%%%%%%%%%%%%%%%%

\section*{Acknowledgements}
M.P. would like to acknowledge NIT Andhra Pradesh for the fellowship. T.P. would like to acknowledge UGC DAE CSR (Grant No. CRS/2021-22/02/487) and SERB (Grant No. CRG/2022/008197) for their financial support. P.K.M. and H.S. feel thankful for GIMRT program (202606-CRKEQ-0513), IMR, Tohoku University, through which the transport properties were measured. S.P. and V.K. sincerely acknowledge the National Supercomputing Mission (NSM) for providing computing resources through ‘PARAM SEVA’ at IIT Hyderabad. S.P. acknowledges DST-INSPIRE for a research fellowship, and V.K. acknowledges support from the DRDO Project No. ERIP/ER/202312003/M/01/1853.

% References
\medskip

% Use the following code if you wish to generate your bibliography with BibTeX;
% replace the string "MSP-template" below with the name(s) of
% the BibTeX data base(s) you want to use.
% The resulting bibliography-output (the content of the .bbl file)
% must be pasted back into this file before submission.
% Please also include your BibTeX data base file(s) in your submission
% so that we can re-run BibTeX if necessary.
%
%\bibliographystyle{MSP}
%\bibliography{MSP-template}

%\bibliographystyle{unsrt}
\bibliography{GdGaSireference}

% Figures/tables and captions
% Permission statements are required for all figures reproduced or adapted from previously published articles/sources. Please also ensure that all necessary permissions to reproduce images have been received
% Please remove these statements for original figures

% Please provide Biographies and photos for Essays, Feature Articles, Progress Reports, Reviews, and Perspectives for those authors who should be highlighted  
% These should be at most 100 words long
% For other article types this section can be removed
% Photographs should be 40mm broad and 50 mm high

% Table of contents entry should be 50 - 60 words long
% Image should be 55 mm broad and 50 mm high or 110 mm broad and 20 mm high
\clearpage

%\begin{figure}
%\centering
%\textbf{TOC Graphic}\\
%\medskip
%\includegraphics[width=1\textwidth]{}
%\medskip
%%\caption*{ToC Entry}
%\end{figure}

\end{document}

\begin{titlepage}
\begin{center}

\vspace*{2.5cm}

{\Huge\bfseries Supplementary Information}\\[1.5cm]

{\Large\bfseries
Spin-Split Weyl States, Multiband Anisotropic Magnetotransport, and Intrinsic Spin Hall Effect in Polar Antiferromagnetic $\mathrm{GdGaSi}$
}

\vspace{1.5cm}

{
Manikantha Panda$^{1}$,
Prabuddha Kant Mishra$^{2}$,
Sonali S. Pradhan$^{3}$,
Haribrahma Singh$^{2}$,

Ashok Kumar Ganguli$^{2,5, *}$,
V. Kanchana$^{3,*}$,
Tapas Paramanik$^{1,\dagger}$
}

\vspace{1cm}

\begin{flushleft}
\small
$^{1}$ Department of Physics, National Institute of Technology Andhra Pradesh, Tadepalligudem 534101, India\\[3pt]

$^{2}$ Department of Chemistry, Indian Institute of Technology Delhi, New Delhi 110016, India\\[3pt]

$^{3}$ Department of Physics, Indian Institute of Technology Hyderabad, Kandi, Sangareddy 502285, Telangana, India\\[3pt]

$^{5}$ Department of Chemical Sciences, Indian Institute of Science Education and Research Berhampur, Odisha 760003, India
\end{flushleft}

\vspace{0.7cm}
\noindent
\small
$^{*}$Corresponding author:
\href{mailto:ashok@chemistry.iitd.ac.in }{ashok@chemistry.iitd.ac.in }

\medskip
\noindent
\small
$^{*}$Corresponding author:
\href{mailto:kanchana@phy.iith.ac.in}{kanchana@phy.iith.ac.in}

\medskip

\noindent
$^{\dagger}$Corresponding author:
\href{mailto:tapas.phys@nitandhra.ac.in}{tapas.phys@nitandhra.ac.in}

\vfill

\end{center}
\end{titlepage}

% Start page numbering
\setcounter{page}{2}

\pagestyle{fancy}
\fancyhf{}
\rhead{\thepage}
\renewcommand{\headrulewidth}{0pt}

%%%%%%%%
\section{Experimental details}

Single crystals of GdGaSi were grown using the self-flux method. Stoichiometric amounts of high-purity Gd, Ga, and Si were arc-melted in an arc furnace under a high-purity argon atmosphere to ensure homogeneity. The obtained ingot was ground into a fine powder using an agate mortar and pestle. The powder was then mixed with excess Ga flux in a molar ratio of 1:7 and loaded into an alumina crucible, which was subsequently placed inside a silica tube and sealed under high vacuum.
The sealed tube was heated to 1100~$^\circ$C over a period of 24~h in a box furnace and held at this temperature to ensure complete melting. It was then slowly cooled to 600~$^\circ$C at a rate of 3~$^\circ$C~h$^{-1}$. After reaching 600~$^\circ$C, the excess Ga flux was removed by centrifugation. Residual Ga on the crystal surfaces was further removed by etching in aqueous HCl. Shiny rectangular single crystals with typical dimensions of approximately $3 \times 2 \times 0.4$~mm$^3$ were obtained.
Single-crystal X-ray diffraction measurements were performed using a Bruker AXS diffractometer to confirm the crystal structure. The chemical composition was verified by energy-dispersive X-ray analysis (EDAX) using a ZEISS field-emission scanning electron microscope (FE-SEM). Magnetic and transport measurements were carried out on the same single crystals using a Quantum Design Physical Property Measurement System (PPMS) in order to avoid uncertainties arising from different demagnetization factors.

\section{Computational details }

First-principles electronic-structure calculations were carried out within density functional theory (DFT) \cite{hohenberg1964inhomogeneous}, employing the projector augmented-wave (PAW) method \cite{blochl1994projector} as implemented in the Vienna \textit{ab initio} simulation package (VASP) \cite{kresse1996efficiency,kresse1999ultrasoft}. The exchange-correlation effects were described using the Perdew--Burke--Ernzerhof (PBE) generalized-gradient approximation \cite{perdew1996generalized}. Structural relaxations were continued until the residual Hellmann--Feynman forces on each atom were below 0.01~eV/\AA. A plane-wave cutoff energy of 600~eV was adopted throughout, while the total-energy convergence criterion was set to $10^{-8}$~eV. The Brillouin zone was sampled using a dense $\Gamma$-centered $12 \times 12 \times 6$ $k$-point grid within the Monkhorst--Pack scheme \cite{monkhorst1976special}. The on-site Coulomb interaction associated with the localized Gd \textit{f}-electrons was treated within the GGA+$U$ framework, using an effective Hubbard parameter of $U_{\mathrm{eff}}=6$~eV following the Dudarev formalism \cite{dudarev1998electron}.

For the investigation of the topological characteristics, an effective tight-binding Hamiltonian was constructed in the Wannier representation using the WannierTools package \cite{wu2018wanniertools}. The corresponding maximally localized Wannier functions were obtained with the Wannier90 code \cite{Mostofi2008Wannier90}.

The intrinsic spin Hall conductivity (SHC) of GdGaSi was evaluated using the Kubo linear-response approach as implemented in Wannier90~\cite{Guo2005,Qiao2018}. The SHC tensor is given by
\begin{equation}
\sigma_{\alpha\beta}^{\gamma}
=
\frac{e\hbar}{(2\pi)^3}
\int_{\mathrm{BZ}} d\mathbf{k}
\sum_n
f_{n\mathbf{k}}
\Omega_{n,\alpha\beta}^{\gamma}(\mathbf{k}),
\label{eq1}
\end{equation}
where the corresponding spin Berry curvature is defined as
\begin{equation}
\Omega_{n,\alpha\beta}^{\gamma}(\mathbf{k})
=
-2\,\mathrm{Im}
\sum_{m\neq n}
\frac{
\langle n\mathbf{k}|\hat{J}_{\alpha}^{\gamma}|m\mathbf{k}\rangle
\langle m\mathbf{k}|\hat{v}_{\beta}|n\mathbf{k}\rangle
}{
(E_{n\mathbf{k}}-E_{m\mathbf{k}})^2
}.
\label{eq2}
\end{equation}
Here, $\hat{J}_{\alpha}^{\gamma}=\frac{1}{2}\{\hat{v}_{\alpha},\hat{s}_{\gamma}\}$ denotes the spin-current operator, while the velocity operator is defined as $\hat{v}_{\beta}=\frac{1}{\hbar}\partial\hat{H}(\mathbf{k})/\partial k_{\beta}$. The quantities $f_{n\mathbf{k}}$ and $E_{n\mathbf{k}}$ represent the Fermi--Dirac occupation factor and the energy of the $n$th Bloch state, respectively. The Brillouin-zone integration was evaluated on a dense $k$-point grid using the Wannier-interpolated tight-binding Hamiltonian.

\section{Structural studies: XRD and EDAX}

From the refinement of room-temperature X-ray diffraction data, GdGaSi is found to crystallize in a tetragonal lattice with space group $I4_1md$ (No.~109), with lattice parameters $a = b = 4.14$~Å and $c = 14.23$~Å. The compound adopts the LaPtSi-type structure and is isostructural with related materials such as CeAlSi~\cite{Alam_CeAlSi}, GdAlSi \cite{Nag2024GdAlSi}, and NdAlSi \cite{gaudet2021weyl}. The unit cell symmetry is particularly important, as it governs the emergence of nontrivial features at specific high-symmetry points in the Brillouin zone.
The structure is non-centrosymmetric and body-centered tetragonal, lacking an inversion center, which distinguishes this family of compounds. The atomic positions are described by the $4a$ Wyckoff sites, where Gd, Ga, and Si occupy symmetry-related positions along the crystallographic $c$-axis, forming a three-dimensional yet anisotropic framework. Structurally, the lattice can be viewed as stacked layers of rare-earth and (Ga/Si) atoms along the $c$-axis; however, due to the absence of inversion symmetry, the stacking is non-equivalent along the $+c$ and $-c$ directions, resulting in a polar crystal structure. In this arrangement, each Gd ion is coordinated by three Ga and three Si atoms, forming a trigonal prismatic polyhedral unit (see \textcolor{blue}{Fig.~ 1 (c)} of main text).
%%%%%%%%%%%%%%%%%%%%%%%%%%%%%%%%%%%%
\begin{figure*}[http]
\begin{center}   
\includegraphics[width=1 \linewidth,angle=0,clip=true]{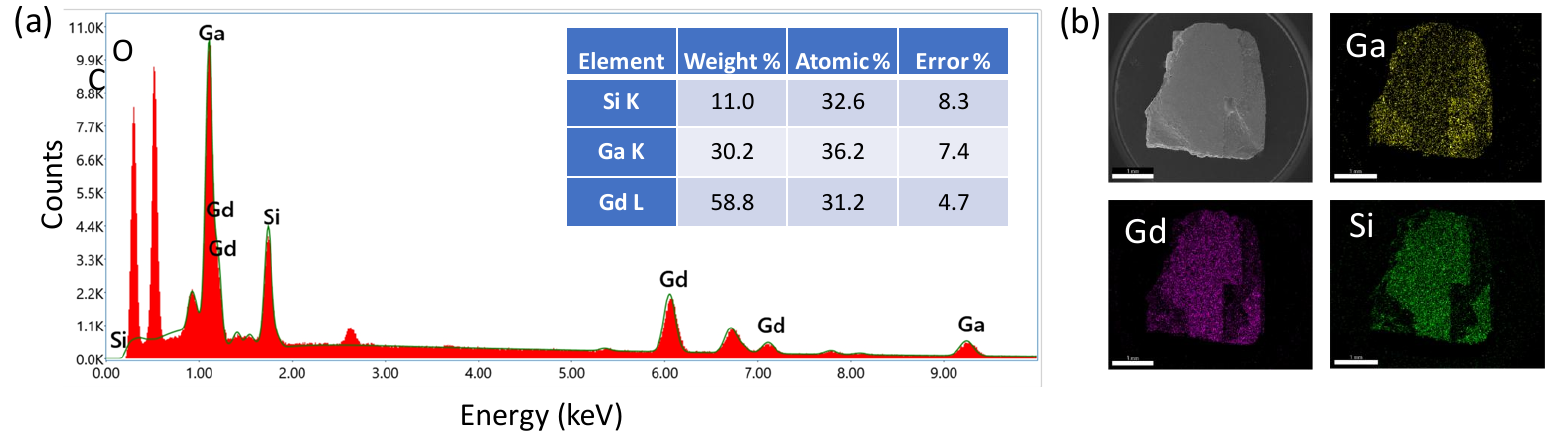}
\caption{(Color online) (a) Energy dispersive spectra of GdGaSi with compositional information. (b) FE-SEM image of GdGaSi with the mapping of constituent elements.}
\label{EDX}
\end{center}
\end{figure*}

%%%%%%%%%%%%%%%%%%%%%%%%%%%%%%%%%%%%%
%%%%%%%%%%%%%%%%%%%%%%%%%%%%%%%%%%%%%%%%%%%%%%%%%%
\begin{table}[htbp]
\centering
\scriptsize
\caption{Crystallographic parameters of GdGaSi obtained from single-crystal X-ray diffraction refinement.}
\label{table1}
\begin{tabular}{lccc}
\hline
Parameter & \multicolumn{3}{c}{Value} \\
\hline
Space group & \multicolumn{3}{c}{$I4_{1}md$} \\
Space group No. & \multicolumn{3}{c}{109} \\
$a$ (\AA) & \multicolumn{3}{c}{4.126(3)} \\
$c$ (\AA) & \multicolumn{3}{c}{12.279(9)} \\
\hline
Atom & Wyckoff site & $(x,y,z)$ & Occupancy \\
\hline
Gd & $4a$ & $(1.0000,\;1.0000,\;0.5001)$ & 1 \\
Ga & $4a$ & $(0.5000(1),\;0.5000(1),\;0.5830(2))$ & 1 \\
Si & $4a$ & $(0.5000(1),\;0.5000(1),\;0.4171(1))$ & 1 \\
\hline
\end{tabular}
\end{table}
%%%%%%%%%%%%%%%%%%%%%%%%%%%%%%%%%%%%%%%%%%%%%%%%%%

From a symmetry perspective, the $I4_1md$ space group contains a fourfold screw axis ($4_1$) along the $c$-axis, along with mirror and glide mirror planes, but no inversion symmetry. This broken inversion symmetry, combined with tetragonal symmetry, plays a crucial role in determining the electronic structure of this family and can lead to nontrivial band topology and anisotropic transport behavior.

Energy-dispersive X-ray analysis (EDAX) confirms the near-stoichiometric composition of the compound within the permissible experimental error. The elemental mapping shown in \textcolor{blue}{Fig.~S1} further verifies the presence of all constituent elements with good spatial homogeneity.

\section{dc magnetization}
%%%%%%%%%%%%%%%%%%%%%%%%%%%%%%%%%
\begin{figure*}[htb]
    \centering
    \includegraphics[width=13cm, keepaspectratio=true]{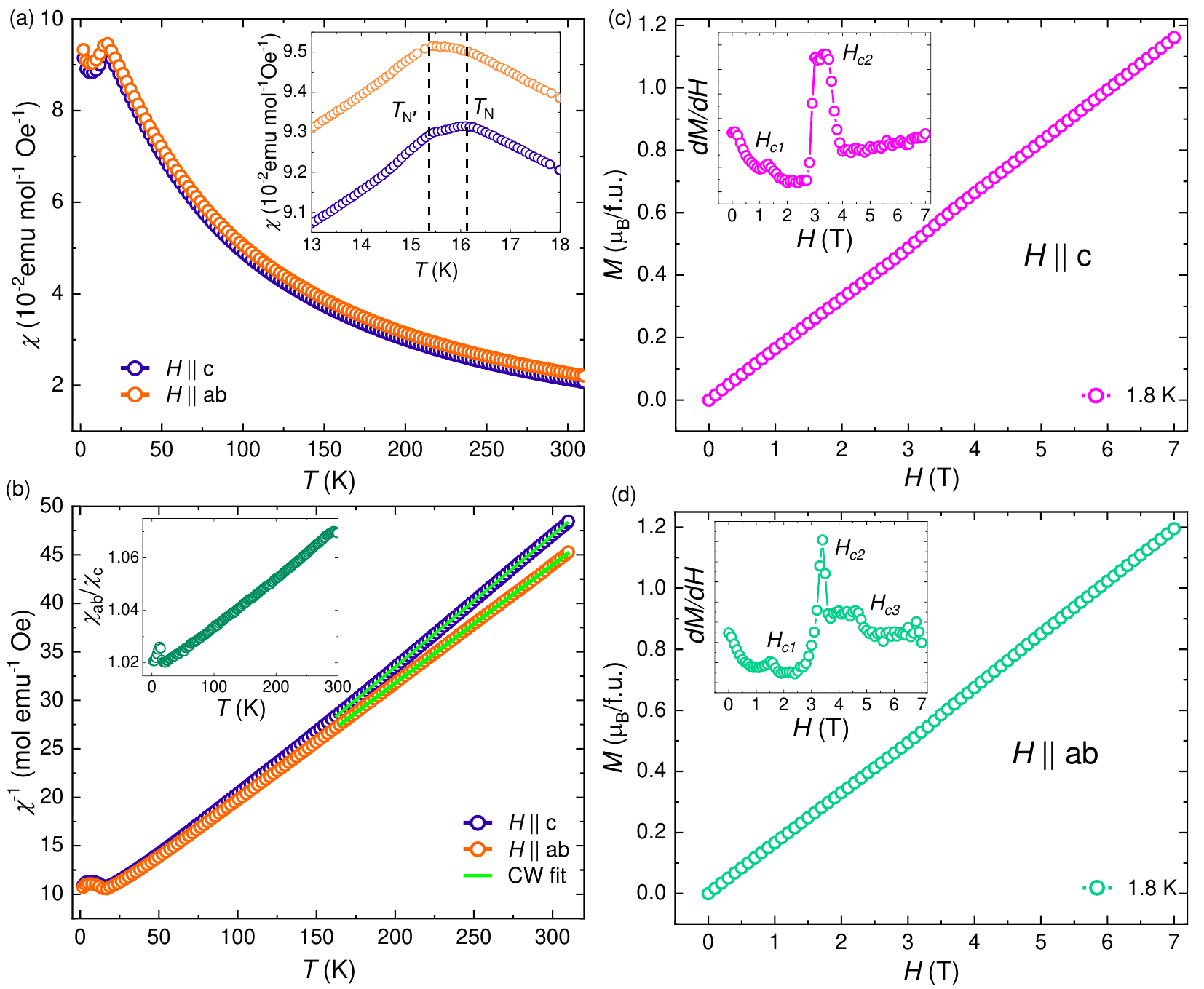}
    \caption{(a) Temperature dependence of the magnetic susceptibility measured in the ZFC mode over the temperature range of 2--310~K under an applied magnetic field of 0.1~T along the $c$-axis and $ab$-plane. (b) Temperature dependence of the inverse magnetic susceptibility under the same conditions. (c,d) Isothermal magnetization curves, $M(H)$, measured at 1.8~K as a function of the applied magnetic field along the $c$-axis and $ab$-plane, respectively. The insets show the corresponding $dM/dH$ versus $H$ curves.}
    \label{DC}
\end{figure*}
%%%%%%%%%%%%%%%%%%%%%%%%%%%%%%%%
%%%%%%%%%%%%%%%%%%%%%%%%%%%%%%%%%%%%
\begin{figure*}[http]
\begin{center}   
\includegraphics[width=0.8\linewidth,angle=0,clip=true]{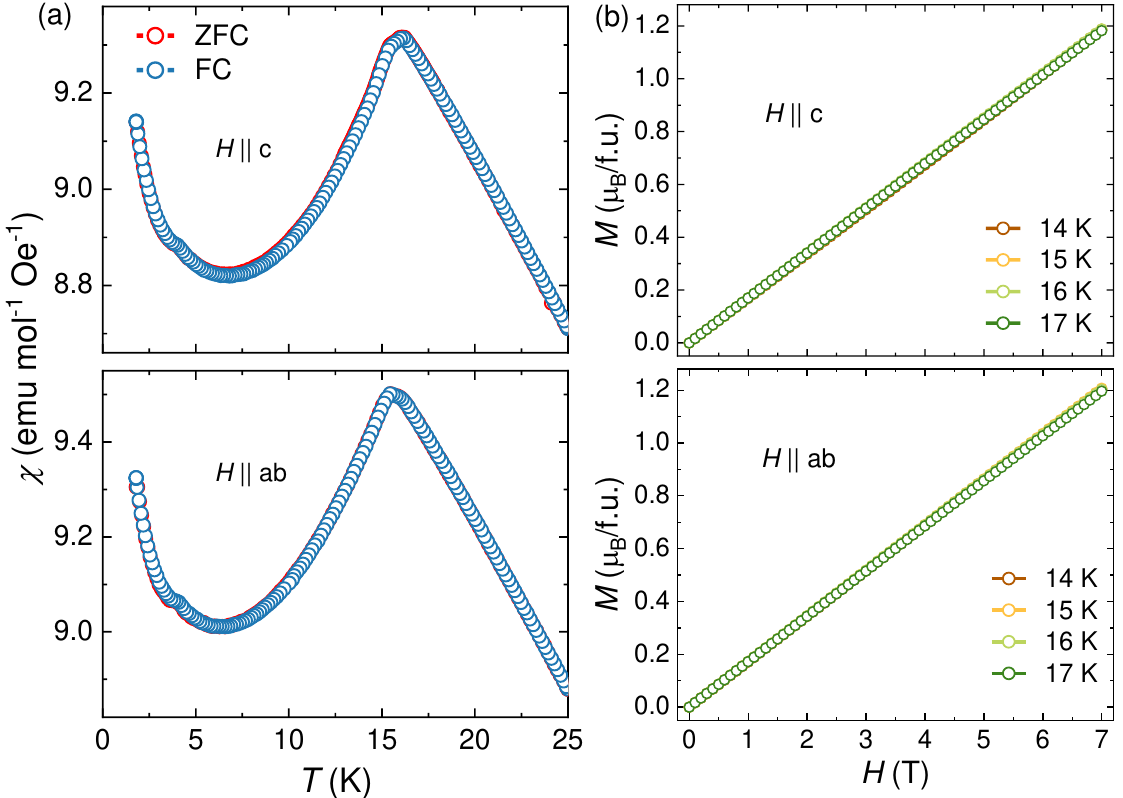}
\caption{(Color online) (a) Temperature dependence of the dc magnetic susceptibility measured with the applied magnetic field along the \(c\)-axis and within the \(ab\)-plane under an applied field of 0.1 T. (b) Isothermal magnetization curves, \(M(H)\), measured at various temperatures with the magnetic field applied along the \(c\)-axis and within the \(ab\)-plane. }
\label{MT2}
\end{center}
\end{figure*}

%%%%%%%%%%%%%%%%%%%%%%%%%%%%%%%%%%%%%
Fig.~S\ref{DC}(a) shows the temperature dependence of the dc magnetic susceptibility, $\chi(T)$, measured under an applied magnetic field of 0.1~T along the two crystallographic directions, $H\parallel ab$ and $H\parallel c$. For both field orientations, the susceptibility increases with decreasing temperature. Two successive magnetic transitions are observed near $T=16.1$~K and 15.4~K, as highlighted in the inset of Fig.~S\ref{DC}(a). Below these transitions, the susceptibility decreases, indicating the onset of antiferromagnetic ordering. The distinct temperature dependences of $\chi(T)$ in this region suggest a change in the magnetic response across the two transitions, possibly associated with different magnetic configurations along the two directions.
Fig.~S\ref{DC}(b) presents the inverse susceptibility, $\chi^{-1}(T)$, for both field orientations, together with the corresponding Curie--Weiss (CW) fits in the paramagnetic region of 160--310~K. The fitted Curie--Weiss temperatures are negative for both directions, with $\theta_{\mathrm{CW}}=-60.2$~K for $H\parallel ab$ and $\theta_{\mathrm{CW}}=-46$~K for $H\parallel c$, indicating dominant antiferromagnetic interactions. The effective magnetic moments obtained from the fits are $\mu_{\mathrm{eff}}=8.1~\mu_{\mathrm{B}}$ for $H\parallel ab$ and $\mu_{\mathrm{eff}}=7.67~\mu_{\mathrm{B}}$ for $H\parallel c$, consistent with the expected free-ion effective magnetic moment of Gd$^{3+}$ ($\sim 7.94~\mu_{\mathrm{B}}$). The inset shows the temperature dependence of the susceptibility ratio, $\chi_{ab}/\chi_c$, which remains close to unity, indicating nearly isotropic magnetic susceptibility. This weak magnetic anisotropy is consistent with the $L=0$ ground state of Gd$^{3+}$ and has also been observed in GdAlSi \cite{GdAlSi_laha}.

The isothermal magnetization, $M(H)$, curves measured at 1.8~K for both field orientations, $H\parallel c$ and $H\parallel ab$, up to an applied field of 7~T are shown in Fig.~S2(c,d). The magnetization curves measured at other temperatures are also presented in Fig.~S3 (b). The maximum magnetization values reached for $H\parallel c$ and $H\parallel ab$ are 1.12 and 1.22~$\mu_{\mathrm{B}}$/f.u., respectively, which are substantially lower than the expected saturation moment of Gd$^{3+}$ ($7~\mu_{\mathrm{B}}$/Gd). The magnetization curves exhibit nonlinear behavior with multiple characteristic fields, as further confirmed by the peaks in the field derivative, $dM/dH$, shown in the insets of the respective figures. For $H\parallel c$, the characteristic fields are observed at 1.25 and 3.4~T, whereas for $H\parallel ab$, they occur at 1.25, 3.4, and 4.5~T. These features suggest multiple field-induced magnetic transitions and point to a complex magnetic structure in GdGaSi.

Further, the zero-field-cooled (ZFC) and field-cooled (FC) susceptibility curves measured along both directions at 0.1~T are presented in Fig.~\ref{MT2}(a). No appreciable bifurcation between the ZFC and FC curves is observed, indicating the absence of magnetic irreversibility. Upon further cooling, an upturn in the susceptibility appears near 5~K, consistent with our previous work \cite{GdGaSi}. Fig.~\ref{MT2}(b) presents the virgin isothermal magnetization plots at different temperatures.

\section*{Robustness of the altermagnetic phase}

\begin{figure}[htb]
\centering
\includegraphics[width=\columnwidth,angle=0,clip=true]{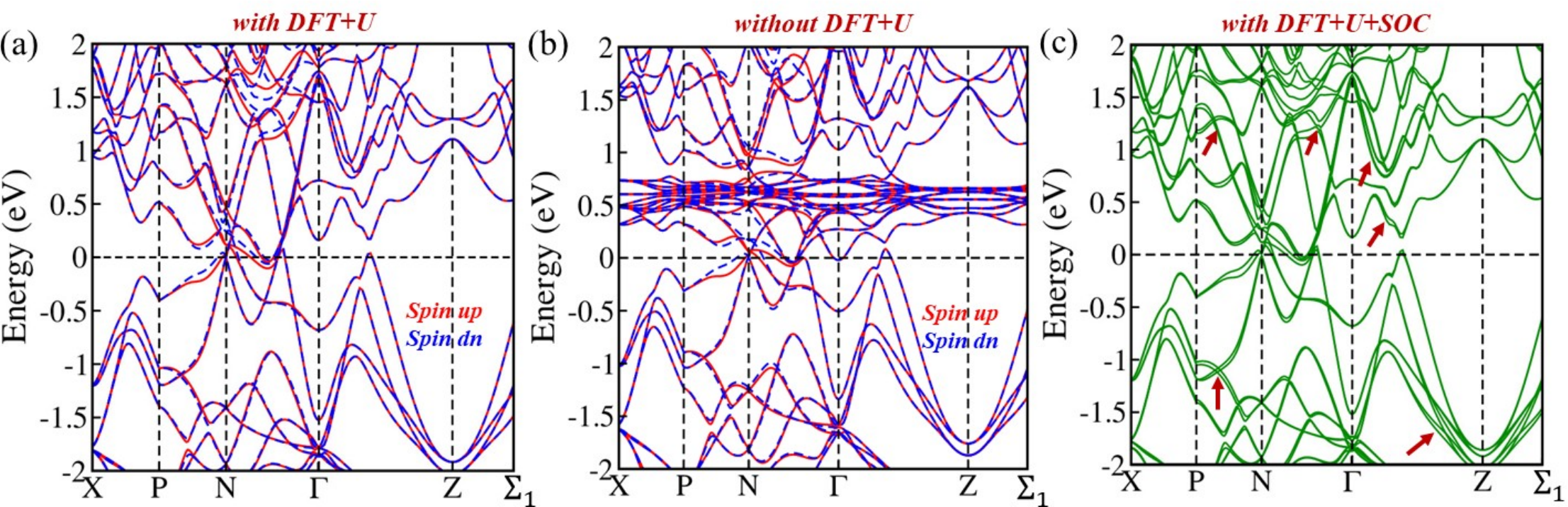}
\caption{(a--b) Bulk electronic band structures of GdGaSi calculated (a) with and
(b) without the on-site Coulomb interaction $U$. (c) Bulk electronic band
structure calculated using DFT+$U$+SOC. }
\label{dftu}
\end{figure}

\begin{figure}[t!]
\centering
\includegraphics[width=0.8\columnwidth,angle=0,clip=true]{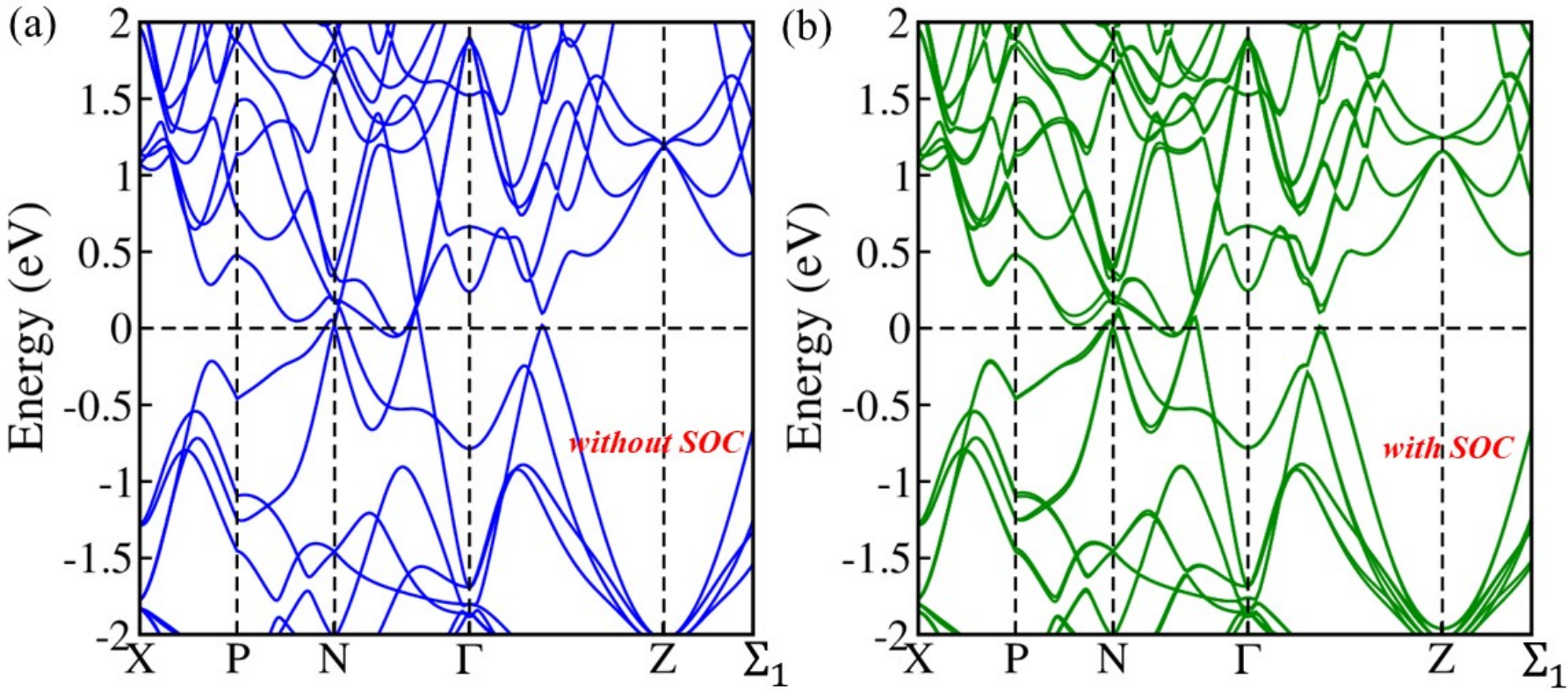}
\caption{Bulk band structure of GdGaSi in the paramagnetic configuration: (a) without SOC and (b) with SOC.}
\label{para}
\end{figure}

As discussed in Sec.~II of the main manuscript, GdGaSi retains its altermagnetic band structure even in the absence of strong electronic correlations associated with the Gd $f$ electrons. Moreover, the inclusion of spin--orbit coupling (SOC) has only a minor effect on the electronic structure. To demonstrate this, we present the electronic band structures of GdGaSi in the AFM1 configuration without on-site Coulomb interaction ($U=0$), as shown in Fig.~\ref{dftu}(b). In addition, the band structures in the paramagnetic phase (with Gd $f$ orbitals treated as core states), calculated without and with SOC, are shown in Fig.~\ref{para}(a,b).

%For comparison, the AFM1 band structures obtained with on-site Coulomb interaction ($U=6.0$~eV), both without and with SOC, are presented in \textcolor{blue}{Figs.~8(c) and 8(f)} of the main manuscript. Even without Hubbard $U$, the band structure in Fig.~S\ref{dftu} retains pronounced momentum-dependent spin splitting, closely resembling the features in \textcolor{blue}{Fig.~8(c)}. The main difference is the presence of Gd-$f$–derived bands near the Fermi level, which are shifted away from $E_F$ upon inclusion of $U$, consistent with increased localization of the Gd $f$ electrons.

The SOC-included band structure shown in Fig.~\ref{dftu}(c) of the main manuscript remains largely similar to that without SOC, indicating a weak SOC effect near the Fermi level. Minor differences are discussed below. In the paramagnetic phase without SOC, all bands are doubly degenerate due to time-reversal symmetry (Kramers degeneracy), as shown in Fig.~\ref{para}(a). When SOC is included, this degeneracy is lifted due to the noncentrosymmetric crystal structure of GdGaSi, resulting in Rashba- or Dresselhaus-type spin splitting, as shown in Fig.~\ref{para}(b). However, this SOC-induced splitting is significantly smaller than the altermagnetic spin splitting observed in the AFM1 configuration without SOC.

\subsection{Fermi velocity}

The spin-resolved Fermi surfaces exhibit distinct average Fermi velocities, reflecting the spin-dependent electronic structure of the altermagnetic state [Fig.~\ref{2dfsba}(a--h)]. For the first Fermi pocket, the average velocities are $3.03\times10^{5}$ and $2.87\times10^{5}\,\mathrm{m\,s^{-1}}$ for the spin-up and spin-down channels, respectively. Similarly, the second pocket exhibits velocities of $3.42\times10^{5}$ and $3.13\times10^{5}\,\mathrm{m\,s^{-1}}$, respectively, with the spin-up channel exhibiting higher velocities in both pockets. In contrast, the third pocket exhibits a higher average velocity in the spin-down channel ($4.62\times10^{5}\,\mathrm{m\,s^{-1}}$) than in the spin-up channel ($3.59\times10^{5}\,\mathrm{m\,s^{-1}}$). The fourth pocket follows the same trend, with velocities of $2.14\times10^{5}$ and $2.80\times10^{5}\,\mathrm{m\,s^{-1}}$ for the spin-up and spin-down channels, respectively. Regarding their dimensionality, the first, second, and fourth pockets exhibit three-dimensional character, whereas the third pocket is predominantly two-dimensional, with its Fermi surface oriented along $k_z$. These variations in Fermi velocities and Fermi-surface dimensionality highlight the distinct spin-dependent characteristics of the altermagnetic electronic structure.

To elucidate the influence of altermagnetic ordering on the Fermi-surface electronic structure, we compare these results with those obtained for the corresponding paramagnetic state [Fig.~\ref{parafs}(a--d)]. The average Fermi velocities of the first, second, third, and fourth Fermi pockets in the paramagnetic state are $6.129\times10^{5}$, approximately $5.0\times10^{5}$, $4.652\times10^{5}$, and $1.618\times10^{5}\,\mathrm{m\,s^{-1}}$, respectively. The first and second pockets therefore exhibit higher average velocities in the paramagnetic state than in either spin channel of the corresponding altermagnetic pockets. For the third pocket, the paramagnetic velocity lies between the spin-up and spin-down values of the altermagnetic state, whereas the fourth pocket exhibits higher velocities in both spin channels upon entering the altermagnetic state. These contrasting trends demonstrate that altermagnetic ordering modifies the Fermi-surface velocities in a pocket-dependent manner while introducing distinct spin-dependent velocities, highlighting its substantial influence on the low-energy electronic structure.

\section*{Spin-polarized bulk Fermi surface}

In the absence of SOC, the bulk FSs of GdGaSi in the AFM1 configuration exhibits pronounced spin splitting. This behavior originates from altermagnetic symmetry, as discussed in Sec.~V of the main manuscript. Notably, the FS not only displays spin-split sheets, but the spin-up and spin-down components are rotated by $90^\circ$ relative to each other. This rotation is a direct consequence of the symmetry transformation that maps opposite spin sublattices, associated with the combined operation $[C_{2} \, || \, C_{4z} \, t]$.

The density of states (DOS) further supports this picture, with a clear difference between the spin-up and spin-down channels reflecting the momentum-dependent spin splitting, as shown in Fig.~\textcolor{blue}{12(a)} of the manuscript, sharp variations in the DOS occur near the Fermi level. The atom-resolved projected DOS (PDOS) indicates that the states near the Fermi level are dominated by Gd-$d$ orbitals, with additional contributions from Ga-$p$ and Si-$p$ states, evidencing strong hybridization. The relatively low DOS at the Fermi level is consistent with the semimetallic nature of the system.

%%%%%%%%%%%%%%%%%%%%%%%%%%%%%%%%%%%%

%%%%%%%%%%%%%%%%%%%%%%%%%%%%%%%

%%%%%%%%%%%%%%%%%%%%%%%%%%%%%%%%%%%%

%%%%%%%%%%%%%%%%%%%%%%%%%%%%%%%
%%%%%%%
%%%%%%%%%%%%%%%%

\begin{figure}[http]
\includegraphics[width= 0.75\columnwidth,angle=0,clip=true]{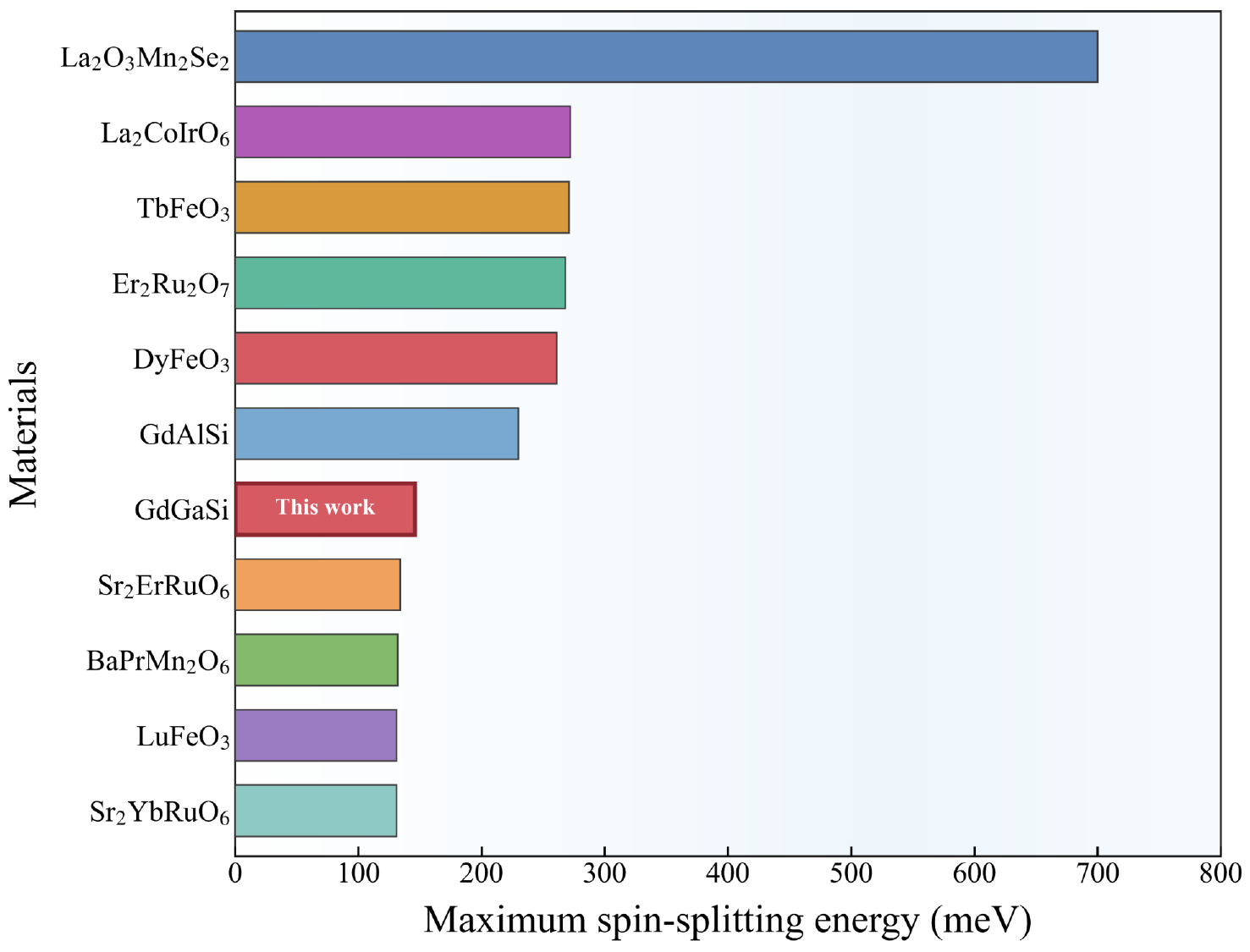}
\caption{Comparison of the maximum spin-splitting energy in rare-earth-based altermagnetic candidates and GdGaSi\cite{Nag2024GdAlSi,Puthusseri2026CePnictides,Sufyan2026HighThroughput}.}
\label{compa}
\end{figure}
%%%%%%%%%%%%%%%%%%%%%%%%%%%%

%%%%%%%%%%%%%%%%%%%%%%%%%%%%%%%
\begin{figure*}[htb]
    \centering
    \includegraphics[width=16cm, keepaspectratio=true]{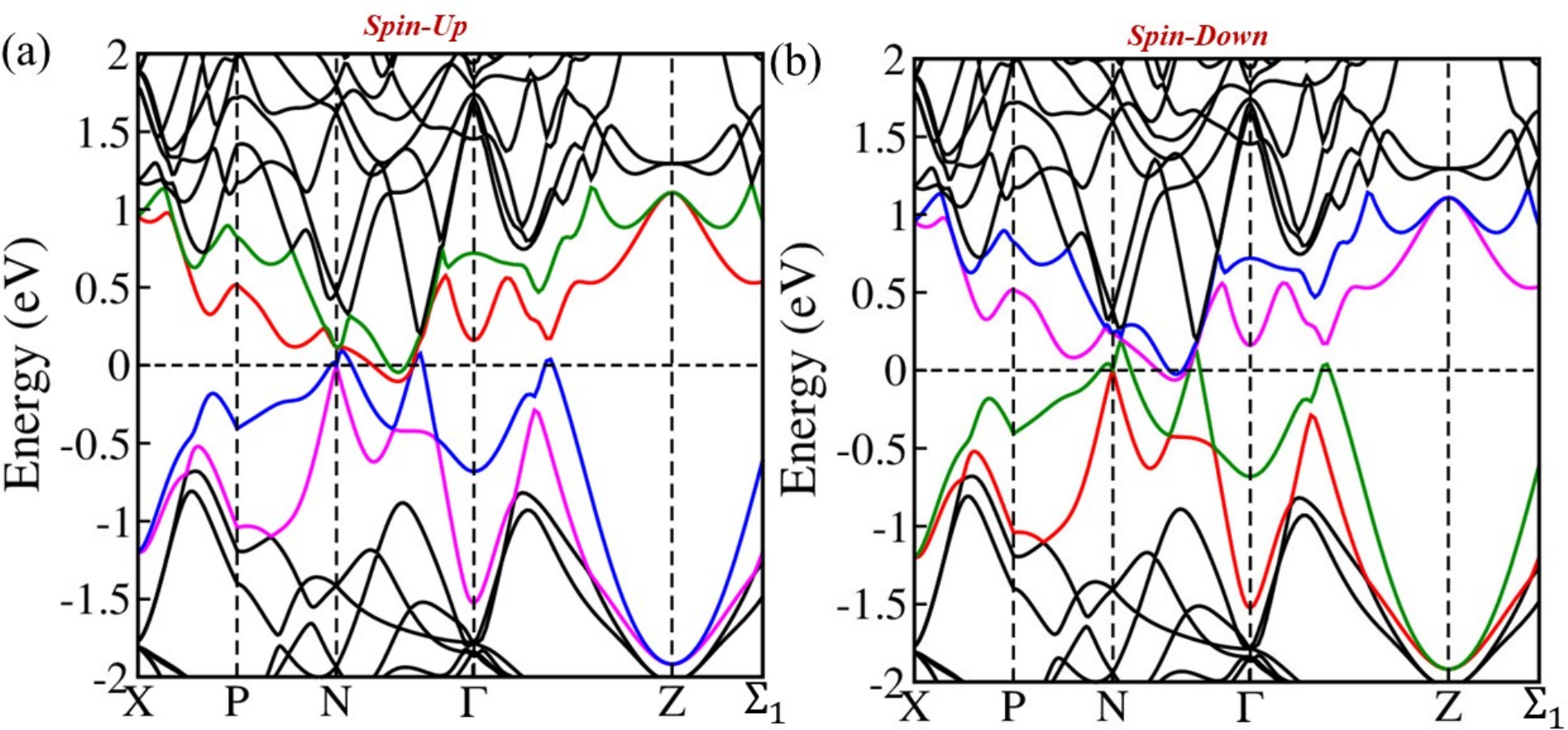}
    \caption{Electronic band structure without SOC, with bands crossing the Fermi level highlighted in color: (a) spin-up and (b) spin-down channels.}
    \label{fsba}
\end{figure*}
%%%%%%%%%%%%%%%%%%%%%%%%%%%%%%%%
%%%%%%%%%%%%%%%%
%%%%%%%%%%%%%%%%%%%%%%%%%%%%%%%
\begin{figure*}[htb]
    \centering
    \includegraphics[width=16cm, keepaspectratio=true]{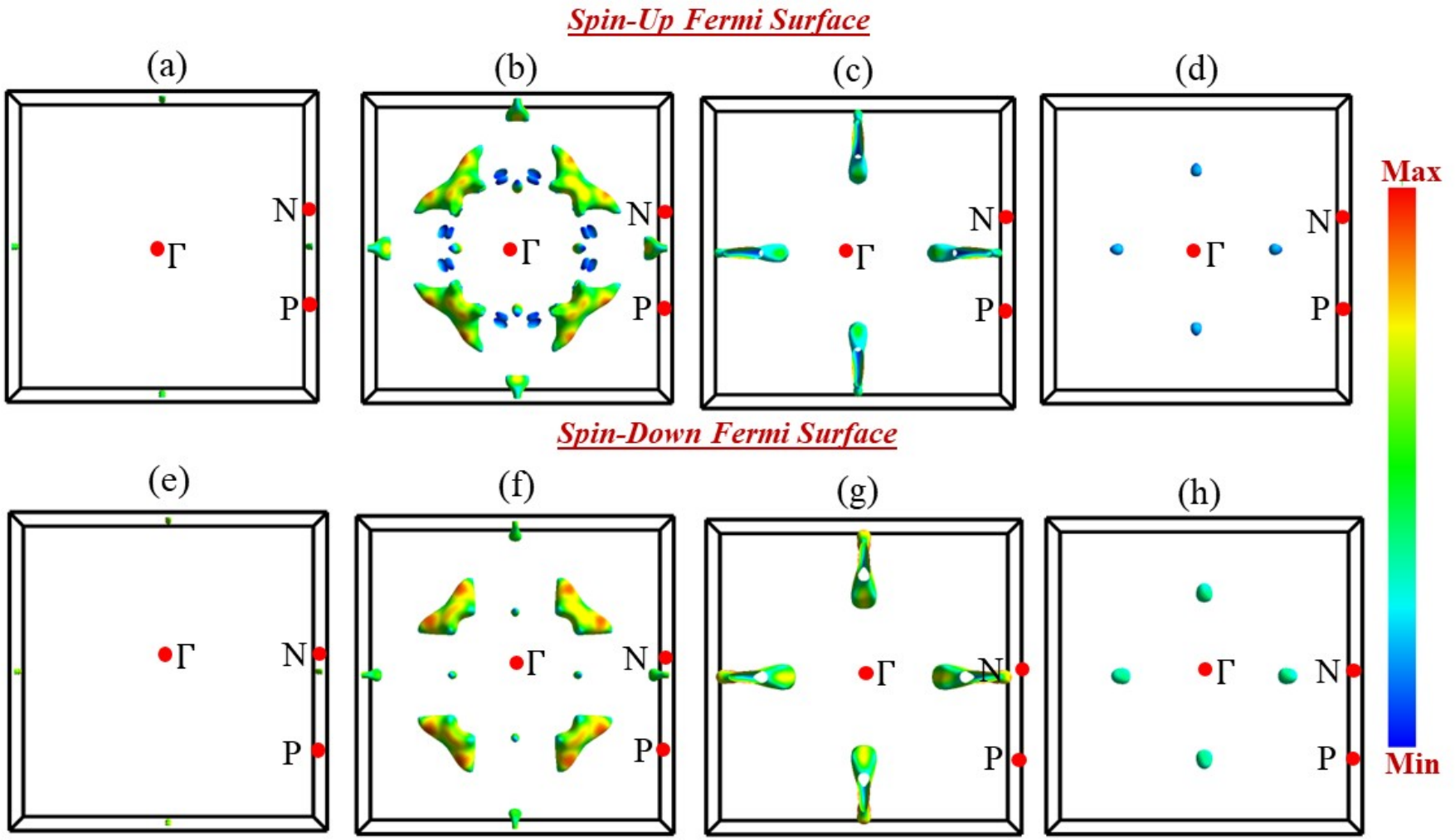}
    \caption{Electronic Fermi-surface plots without SOC for the spin-up (a–d) and spin-down (e–h) channels, with the corresponding Fermi-level-crossing bands highlighted in color (\textcolor{blue}{Fig.~S8}).}
    \label{2dfsba}
\end{figure*}
%%%%%%%%%%%%%%%%%%%%%%%%%%%%%%%%

%%%%%%%%%%
%%%%%%%%%%
\begin{figure}[htb]
    \centering
\includegraphics[width=0.8\columnwidth,clip]{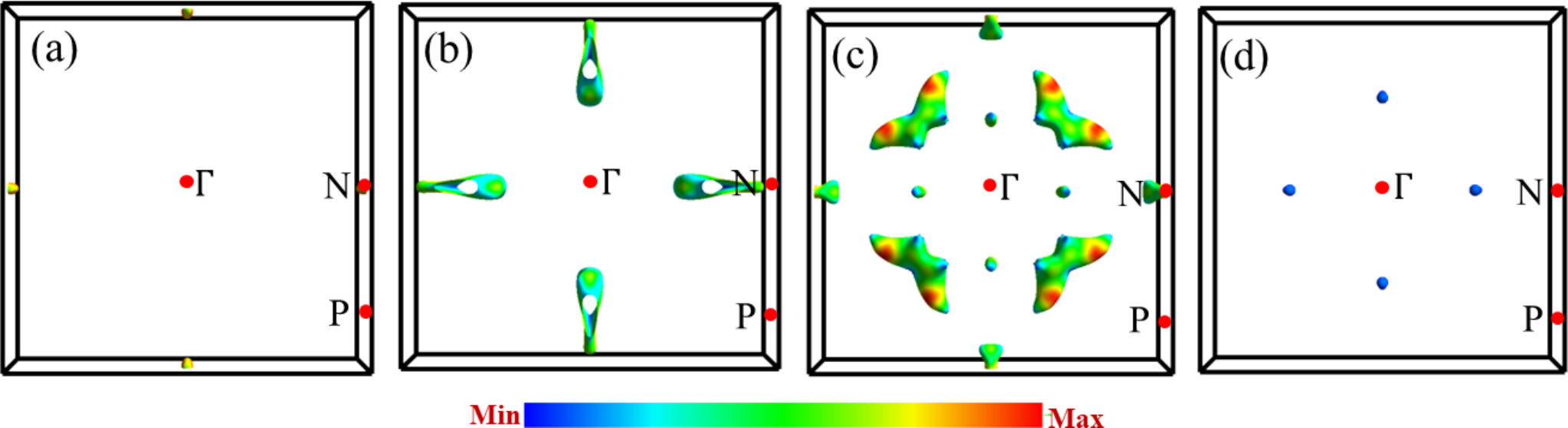}
    \caption{Fermi surface of the paramagnetic state, showing the electron- and hole-like pockets formed by bands crossing the Fermi level.}
    \label{parafs}
\end{figure}
%%%%%%%%%%

%%%%%%%%%%%%%%%%%%%%%%%%%%%%%%%

\begin{table*}[t]
\centering
\caption{Coordinates and chiralities of the identified Weyl points in
GdGaSi, grouped into opposite-chirality pairs.}
\label{tab:weyl_pairs}
\begin{tabular}{c c c}
\hline
Weyl Points & $(k_x,k_y,k_z)$ Coordinates & Chirality \\
\hline

$W_1^{+}$ & $(-0.24621,\;0.00280,\;0.07807)$ & $+1$ \\
$W_1^{-}$ & $(-0.24542,\;-0.00146,\;0.08553)$ & $-1$ \\[2pt]

$W_2^{+}$ & $(-0.16453,\;-0.35642,\;-0.05119)$ & $+1$ \\
$W_2^{-}$ & $(-0.15459,\;-0.35326,\;-0.06196)$ & $-1$ \\[2pt]

$W_3^{+}$ & $(0.00430,\;-0.66932,\;-0.12717)$ & $+1$ \\
$W_3^{-}$ & $(-0.00629,\;-0.66163,\;-0.13801)$ & $-1$ \\[2pt]

$W_4^{+}$ & $(-0.00629,\;0.66151,\;0.13811)$ & $+1$ \\
$W_4^{-}$ & $(0.00430,\;0.66925,\;0.12724)$ & $-1$ \\[2pt]

$W_5^{+}$ & $(-0.66177,\;-0.00636,\;-0.13785)$ & $+1$ \\
$W_5^{-}$ & $(-0.66939,\;0.00435,\;-0.12701)$ & $-1$ \\[2pt]

$W_6^{+}$ & $(0.66931,\;0.00436,\;0.12710)$ & $+1$ \\
$W_6^{-}$ & $(0.66165,\;-0.00636,\;0.13791)$ & $-1$ \\[2pt]

$W_7^{+}$ & $(0.66163,\;0.00635,\;-0.13792)$ & $+1$ \\
$W_7^{-}$ & $(0.66942,\;-0.00435,\;-0.12698)$ & $-1$ \\[2pt]

$W_8^{+}$ & $(0.00628,\;-0.66138,\;0.13823)$ & $+1$ \\
$W_8^{-}$ & $(-0.00429,\;-0.66939,\;0.12715)$ & $-1$ \\[2pt]

$W_9^{+}$ & $(-0.66937,\;-0.00435,\;0.12702)$ & $+1$ \\
$W_9^{-}$ & $(-0.66142,\;0.00636,\;0.13809)$ & $-1$ \\[2pt]

$W_{10}^{+}$ & $(-0.00430,\;0.66946,\;-0.12710)$ & $+1$ \\
$W_{10}^{-}$ & $(0.00630,\;0.66112,\;-0.13841)$ & $-1$ \\[2pt]

$W_{11}^{+}$ & $(0.37993,\;-0.16282,\;0.04380)$ & $+1$ \\
$W_{11}^{-}$ & $(0.37676,\;-0.15627,\;0.06193)$ & $-1$ \\[2pt]

$W_{12}^{+}$ & $(-0.12589,\;0.16985,\;-0.10519)$ & $+1$ \\
$W_{12}^{-}$ & $(-0.12801,\;0.15120,\;-0.11266)$ & $-1$ \\[2pt]

$W_{13}^{+}$ & $(-0.23504,\;-0.12034,\;-0.06135)$ & $+1$ \\
$W_{13}^{-}$ & $(-0.21737,\;-0.12730,\;-0.07340)$ & $-1$ \\[2pt]

$W_{14}^{+}$ & $(-0.41796,\;0.18313,\;0.03451)$ & $+1$ \\
$W_{14}^{-}$ & $(-0.40545,\;0.16396,\;0.04670)$ & $-1$ \\[2pt]

$W_{15}^{+}$ & $(-0.38556,\;0.41448,\;-0.18395)$ & $+1$ \\
$W_{15}^{-}$ & $(-0.41261,\;0.41037,\;-0.17990)$ & $-1$ \\[2pt]

$W_{16}^{+}$ & $(0.26179,\;-0.25050,\;0.14514)$ & $+1$ \\
$W_{16}^{-}$ & $(0.24338,\;-0.27187,\;0.14976)$ & $-1$ \\[2pt]

$W_{17}^{+}$ & $(0.50795,\;0.50457,\;0.00280)$ & $+1$ \\
$W_{17}^{-}$ & $(0.49211,\;0.51628,\;-0.01850)$ & $-1$ \\[2pt]

$W_{18}^{+}$ & $(-0.25371,\;-0.55857,\;-0.12966)$ & $+1$ \\
$W_{18}^{-}$ & $(-0.22906,\;-0.55286,\;-0.14500)$ & $-1$ \\[2pt]

$W_{19}^{+}$ & $(0.50715,\;-0.50543,\;-0.00290)$ & $+1$ \\
$W_{19}^{-}$ & $(0.50628,\;-0.50006,\;-0.03225)$ & $-1$ \\[2pt]

$W_{20}^{+}$ & $(-0.39724,\;-0.20688,\;-0.10759)$ & $+1$ \\
$W_{20}^{-}$ & $(-0.41411,\;-0.19114,\;-0.08755)$ & $-1$ \\[2pt]

$W_{21}^{+}$ & $(0.28734,\;-0.45523,\;0.17772)$ & $+1$ \\
$W_{21}^{-}$ & $(0.26351,\;-0.47532,\;0.18520)$ & $-1$ \\[2pt]

$W_{22}^{+}$ & $(0.
,\;0.20546,\;-0.09263)$ & $+1$ \\
$W_{22}^{-}$ & $(0.41814,\;0.18218,\;-0.06760)$ & $-1$ \\[2pt]

\hline
\end{tabular}
\label{tab:weyl_pairs}
\end{table*}

\begin{table*}[t]
\centering
\caption{Coordinates and chiralities of the identified Weyl points in
GdGaSi, grouped into opposite-chirality pairs.}
\label{tab:weyl_pairs}
\begin{tabular}{c c c}
\hline

$W_{23}^{+}$ & $(-0.16864,\;0.26970,\;0.08702)$ & $+1$ \\
$W_{23}^{-}$ & $(-0.13927,\;0.25928,\;0.06680)$ & $-1$ \\[2pt]

$W_{24}^{+}$ & $(0.13185,\;-0.16422,\;0.10539)$ & $+1$ \\
$W_{24}^{-}$ & $(0.12800,\;-0.12933,\;0.12038)$ & $-1$ \\[2pt]

$W_{25}^{+}$ & $(0.18800,\;0.11615,\;-0.09670)$ & $+1$ \\
$W_{25}^{-}$ & $(0.21501,\;0.13759,\;-0.07932)$ & $-1$ \\[2pt]

$W_{26}^{+}$ & $(0.52483,\;0.37909,\;-0.12112)$ & $+1$ \\
$W_{26}^{-}$ & $(0.55014,\;0.39814,\;-0.09805)$ & $-1$ \\[2pt]

$W_{27}^{+}$ & $(0.01671,\;0.21820,\;0.19281)$ & $+1$ \\
$W_{27}^{-}$ & $(-0.00120,\;0.25113,\;0.20448)$ & $-1$ \\[2pt]

$W_{28}^{+}$ & $(-0.63400,\;0.24395,\;-0.08896)$ & $+1$ \\
$W_{28}^{-}$ & $(-0.59992,\;0.25762,\;-0.10326)$ & $-1$ \\[2pt]

$W_{29}^{+}$ & $(-0.22485,\;0.55170,\;-0.14101)$ & $+1$ \\
$W_{29}^{-}$ & $(-0.25841,\;0.57372,\;-0.12676)$ & $-1$ \\[2pt]

$W_{30}^{+}$ & $(0.16258,\;0.37886,\;-0.03685)$ & $+1$ \\
$W_{30}^{-}$ & $(0.17627,\;0.39415,\;-0.07445)$ & $-1$ \\[2pt]

$W_{31}^{+}$ & $(0.12674,\;-0.08645,\;-0.14872)$ & $+1$ \\
$W_{31}^{-}$ & $(0.12654,\;-0.12494,\;-0.12394)$ & $-1$ \\[2pt]

$W_{32}^{+}$ & $(0.15862,\;0.40298,\;0.06209)$ & $+1$ \\
$W_{32}^{-}$ & $(0.19364,\;0.41213,\;0.09097)$ & $-1$ \\[2pt]

$W_{33}^{+}$ & $(-0.13093,\;0.13015,\;-0.11780)$ & $+1$ \\
$W_{33}^{-}$ & $(-0.11140,\;0.10973,\;-0.15606)$ & $-1$ \\[2pt]

$W_{34}^{+}$ & $(-0.38783,\;0.52650,\;0.11546)$ & $+1$ \\
$W_{34}^{-}$ & $(-0.42789,\;0.49846,\;0.11582)$ & $-1$ \\[2pt]

$W_{35}^{+}$ & $(-0.00549,\;-0.69318,\;0.02399)$ & $+1$ \\
$W_{35}^{-}$ & $(0.00552,\;-0.69324,\;-0.02407)$ & $-1$ \\[2pt]

$W_{36}^{+}$ & $(0.48686,\;0.43739,\;0.11958)$ & $+1$ \\
$W_{36}^{-}$ & $(0.51534,\;0.46021,\;0.08421)$ & $-1$ \\[2pt]

$W_{37}^{+}$ & $(0.69316,\;-0.00545,\;-0.02527)$ & $+1$ \\
$W_{37}^{-}$ & $(0.69312,\;0.00543,\;0.02528)$ & $-1$ \\[2pt]

$W_{38}^{+}$ & $(-0.20875,\;-0.42729,\;0.11799)$ & $+1$ \\
$W_{38}^{-}$ & $(-0.23671,\;-0.44479,\;0.15786)$ & $-1$ \\[2pt]

$W_{39}^{+}$ & $(-0.38170,\;-0.22099,\;-0.11258)$ & $+1$ \\
$W_{39}^{-}$ & $(-0.41487,\;-0.19057,\;-0.08664)$ & $-1$ \\[2pt]

$W_{40}^{+}$ & $(0.36252,\;-0.56760,\;-0.10304)$ & $+1$ \\
$W_{40}^{-}$ & $(0.38825,\;-0.52551,\;-0.12378)$ & $-1$ \\

\hline
\end{tabular}
\end{table*}

%Upon including SOC, the most notable effect is the lifting of spin degeneracy along the $\Gamma$--X--P--U--Z direction, whereas similar effects remain less pronounced along other high-symmetry paths, as shown in Fig.~2(e) of the main manuscript. The magnetic moments of individual Gd atoms in the AFM-I state remain equal in magnitude and are aligned parallel or antiparallel to the crystallographic $c$ axis. This behavior is also evident from projections of the spin component along the $z$ direction (the crystalline $c$ axis), denoted as $\sigma_z$, onto the SOC band structure. The $\sigma_z$-projected SOC band structure, together with the total Berry curvature at the Fermi level, is presented in Fig.~S5. Owing to the weak perturbation introduced by SOC, the alternating pattern of $\sigma_z$ projections remains intact [see Fig.~S5(a)], consistent with the spin-polarized band structure discussed in the main manuscript.

%%%%%%%%%%%%%%%%%%%%%%%%%%%%%%%%%%
\begin{figure*}
    \centering
    \includegraphics[width=0.9\linewidth]{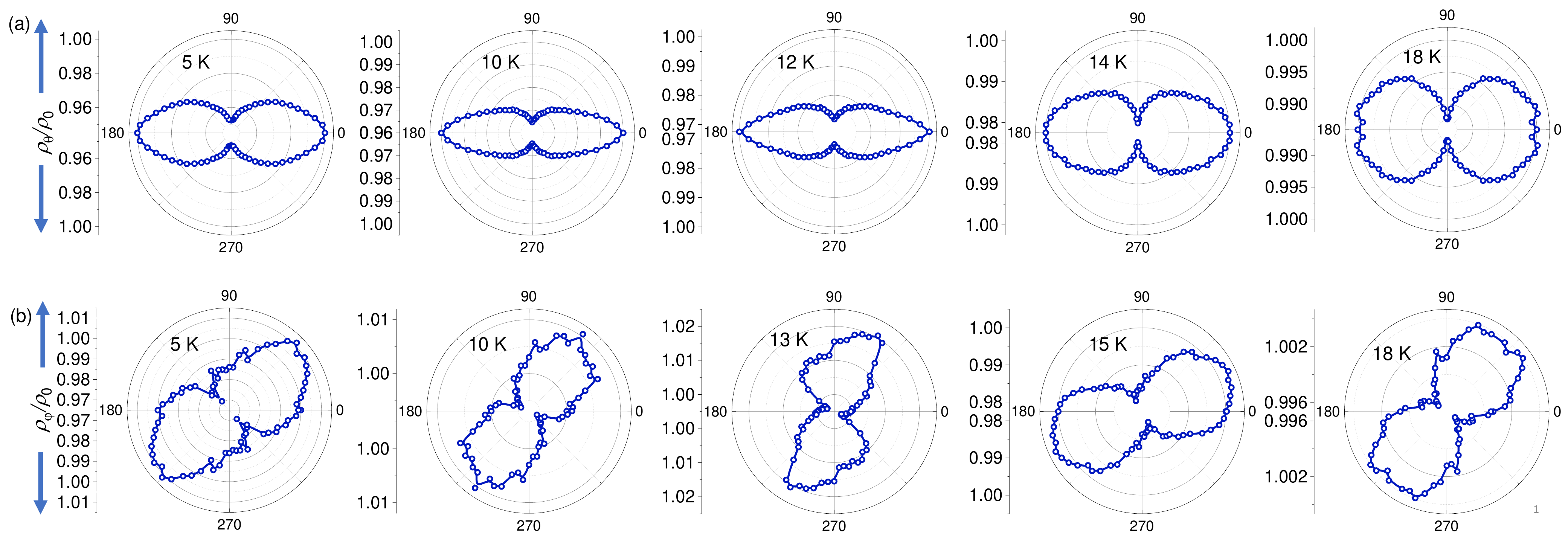}
    \caption{(Color online) The normalized angular magnetoresistance (AMR) in polar plot for different temperatures, at an applied field of 9 T, for (a) out-of-plane and (b) in-plane rotation of B, when current is applied in the ab-plane.}
    \label{AMR5}
\end{figure*}
%%%%%%%%%%%%%%%%%%%%%%%%%%%%%%%
\begin{figure*}
    \centering
    \includegraphics[width=0.9\linewidth]{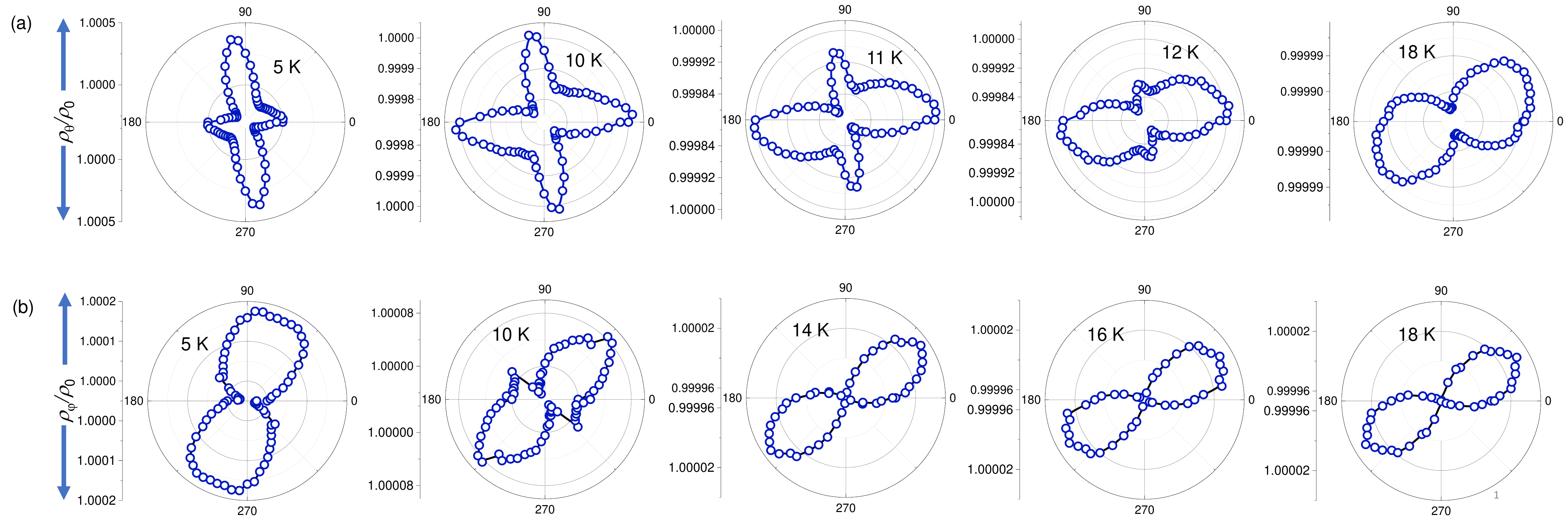}
    \caption{(Color online) The normalized angular magnetoresistance (AMR) in polar plot for different temperatures, at an applied field of 9 T, for (a) out-of-plane and (b) in-plane rotation of B, when current is applied along c-axis.
}
    \label{AMR2}
\end{figure*}

%%%%%%%%%%%%%%%%%%%%%%%%%%%%%%%%%%%%%

%%%%%%%%%%%%%%%%%%%%%%%%%%%%%%%%

\begin{figure*}
    \centering
    \includegraphics[width=0.6\linewidth]{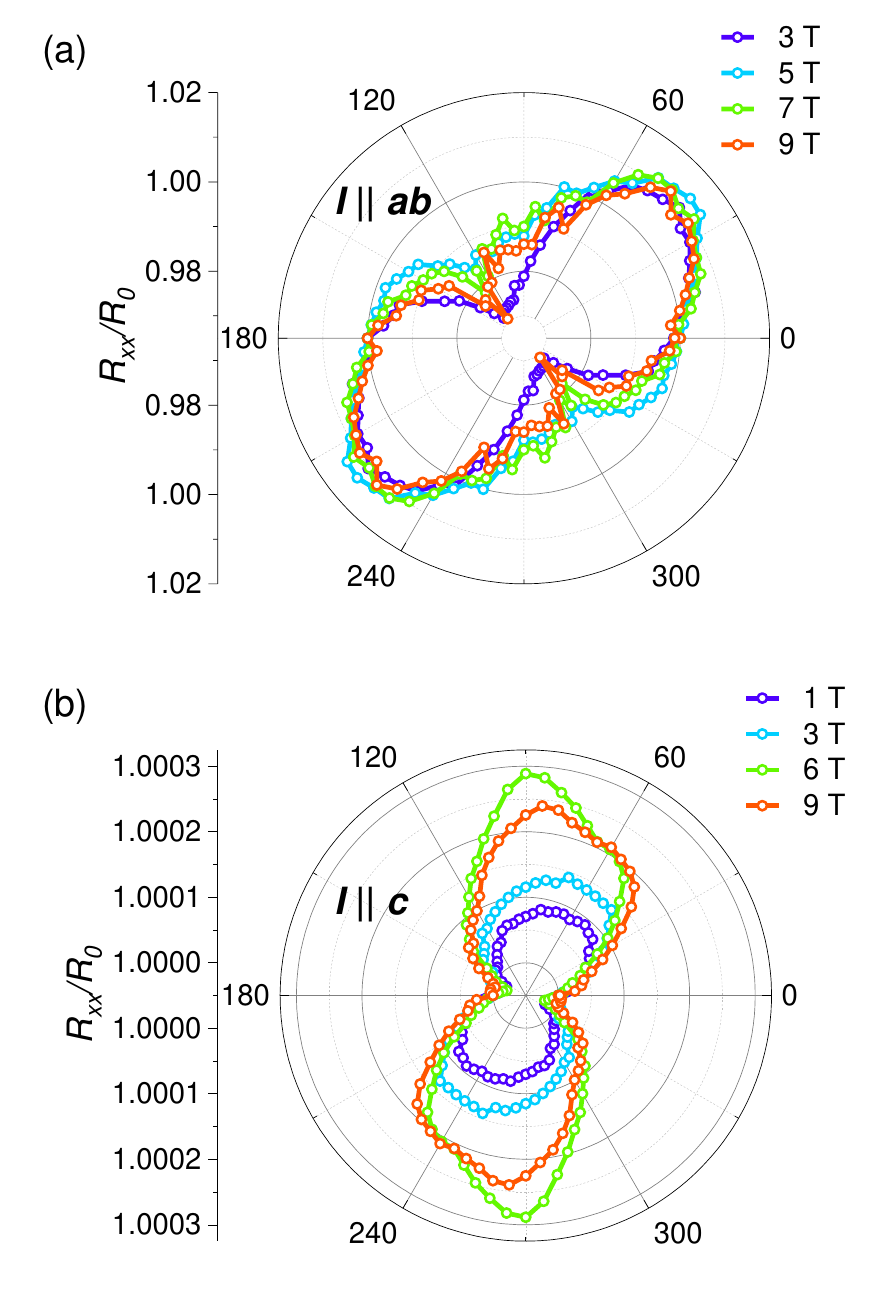}
    \caption{(Color online) Polar plots of the normalized angular magnetoresistance (AMR) for in-plane rotation of the sample at $T = 3$~K under different applied magnetic fields for (a) $I \parallel ab$ and (b) $I \parallel c$.}
    \label{AMR7}
\end{figure*}
%%%%%%%%%%%%%%%%%%%%%%%%%%%
%%%%%%%%%%%%%%%%%%%%
\begin{figure}[t!]
\begin{center}
\includegraphics[width= 0.7\columnwidth,angle=0,clip=true]{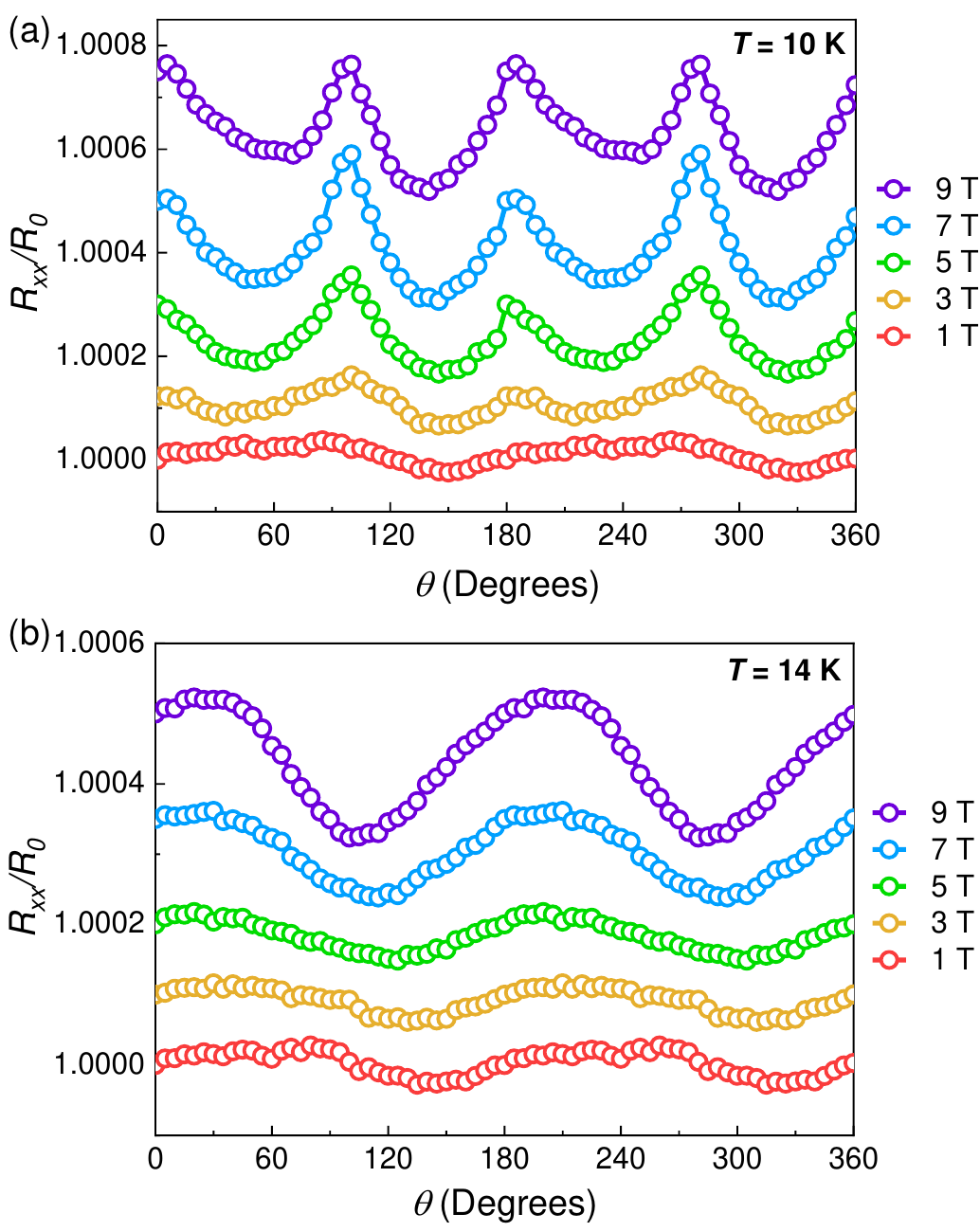}
\caption{(Color online) The normalized angular magnetoresistance (AMR) in cartesian coordinate for different applied fields, at temperature (a) 10 K and (b) 14 K, respectively, when current is applied along the c-axis, and field is rotated out of the plane of sample.}
\label{AMR3}
\end{center}
\end{figure}
%%%%%%%%%%%%%%%%%%%%%%%%%%%%%

%%%%%%%%%%%%%%%%%%%%%%

%\begin{figure}[htb]
    %\centering
    %\includegraphics[width=9.04cm,keepaspectratio=true]{GGS_AMR_ab_3 K_fig9.pdf}
   % \caption{The normalized angular magnetoresistance (AMR) in (a) cartesian coordinate and (b) polar plot for different applied fields, at temperature 3 K, when current is applied along the ab-plane and field is rotated in the plane of the sample. }
    %\label{AMR4}
%\end{figure}
%%%%%%%%%%%%%%%%%%%%%%%%%%%%%%%%%%%%%%%%%%%%%%%%%%%%%%%%%%%

%%%%%%%%%%%%%%%%%%%%%%%%%%%%%%%
\begin{figure*}[htb]
    \centering
    \includegraphics[width=14cm, keepaspectratio=true]{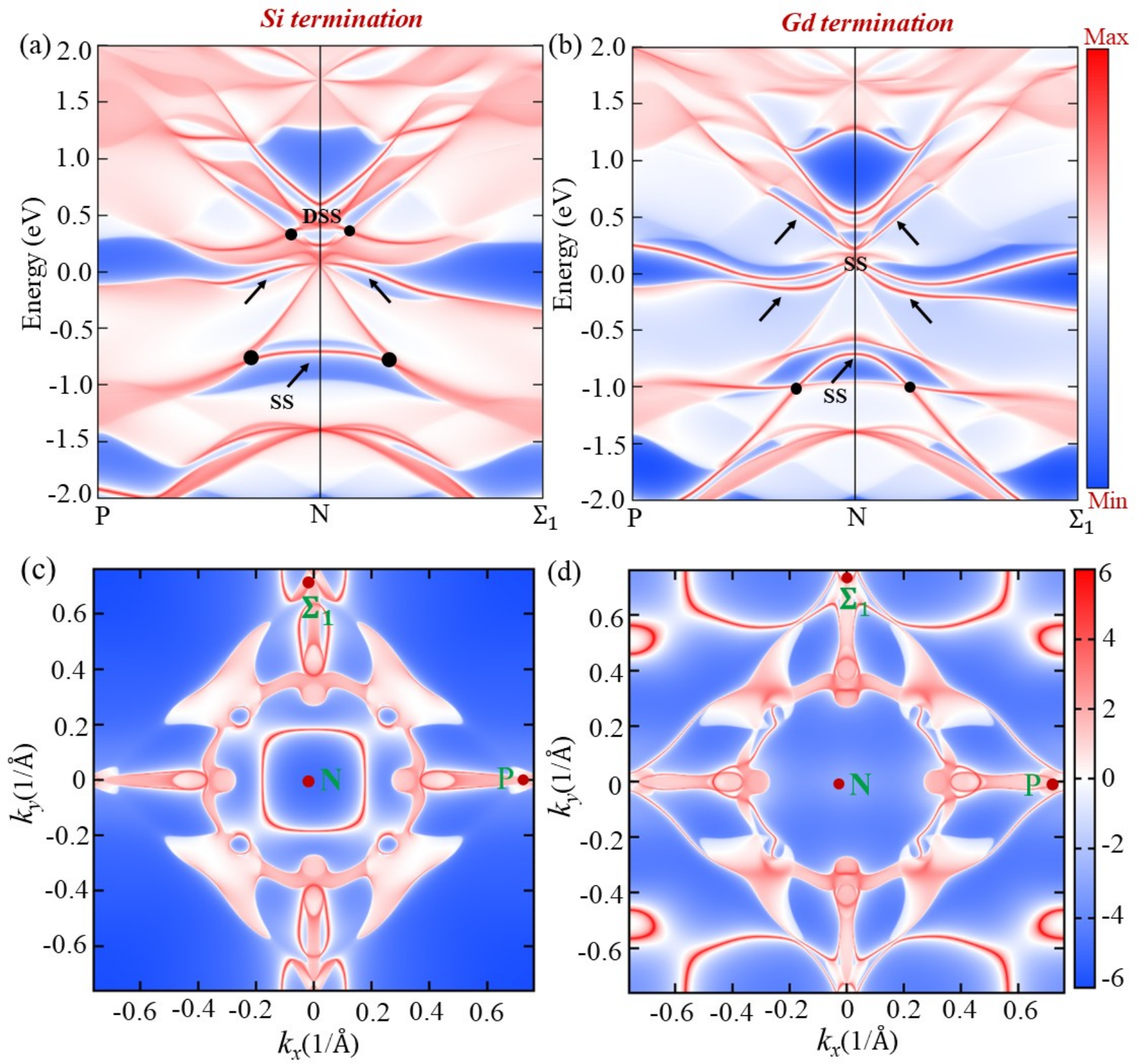}
\caption{Spin-resolved surface electronic structure of the GdGaSi (001) surface, represented by the surface Green's function for the Si-terminated (a) and Gd-terminated (b) surfaces. (c,d) Corresponding Fermi-surface contours in the spin-down channel.}
    \label{gdss}
\end{figure*}
%%%%%%%%%%%%%%%%%%%%%%%%%%%%%%%%

%%%%%%%%%%
\begin{figure*}[htb]
    \centering
    \includegraphics[width=14cm, keepaspectratio=true]{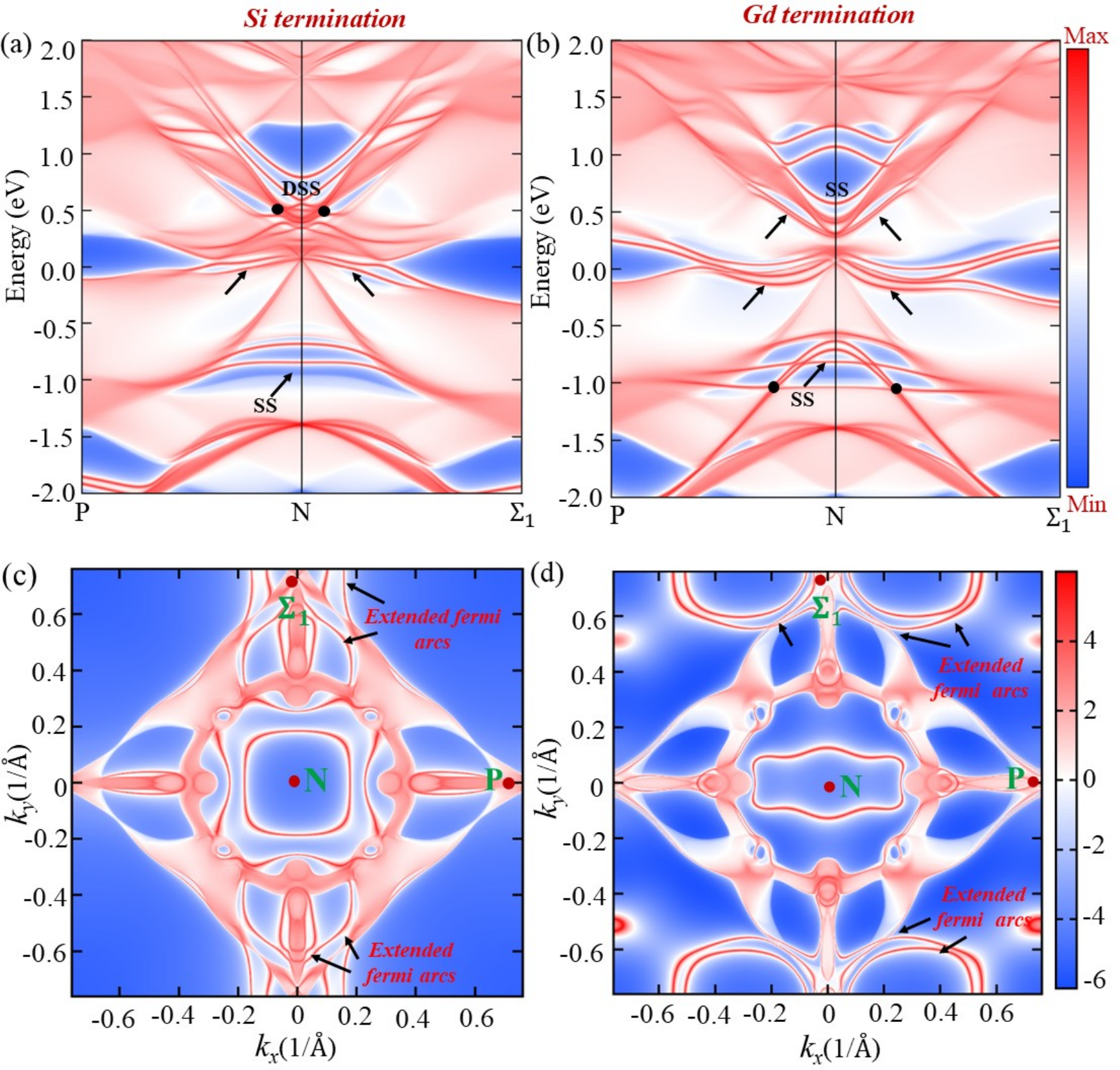}
\caption{Surface Green's function of the GdGaSi (001) surface for the Si-terminated (a) and Gd-terminated (b) surfaces. (c,d) Corresponding Fermi-surface contours with SOC.}
    \label{gdss}
\end{figure*}
%%%%%%%%%%%%%%%%%%%%%%%%%%%%%%%%

\begin{table}[htbp]
\centering
\caption{Calculated spin Hall conductivity (SHC) tensor components of GdGaSi at the Fermi level and their maximum absolute values within the investigated energy range.}
\label{shc2}
\begin{tabular}{lccc}
\hline
Component &
$\mathrm{SHC}(E_F)$ &
$\mathrm{Max}|\mathrm{SHC}|$ &
$E-E_F$ (eV) \\
& \multicolumn{2}{c}{$(\hbar/e)\,\mathrm{S/cm}$} & \\
\hline
$\sigma_{yz}^{x}$  & $-221.64$ & $-293.51$ & $0.165$ \\
$\sigma_{zy}^{x}$  & $196.91$  & $334.10$  & $0.897$ \\
$\sigma_{xz}^{y}$  & $254.37$  & $306.57$  & $0.153$ \\
$\sigma_{zx}^{y}$  & $-176.46$ & $-233.48$ & $0.887$ \\
$\sigma_{xy}^{z}$  & $-448.25$ & $-640.29$ & $0.073$ \\
$\sigma_{yx}^{z}$  & $448.59$  & $653.15$  & $0.073$ \\
\hline
\end{tabular}
\end{table}

\clearpage

\newpage
\bibliographystyle{unsrt}
\bibliography{GdGaSireference}